\documentclass[
  prl,
  twocolumn,
  superscriptaddress,
  aps,
  amsmath,
  amssymb,
  floatfix,
  10pt,
  longbibliography,
  nobalancelastpage
]{revtex4-2}

\usepackage{graphicx}
\graphicspath{{figures/}}
\usepackage{bm}
\usepackage{mathtools}
\usepackage{microtype}
\usepackage{xcolor}
\usepackage[colorlinks=true,allcolors=blue,pdfpagemode=UseNone,pdfpagelayout=OneColumn,pdfstartview=FitH]{hyperref}
\newcommand{\ii}{\mathrm{i}}
\newcommand{\ee}{\mathrm{e}}
\newcommand{\dd}{\mathrm{d}}
\newcommand{\GI}{G_{\mathrm I}}
\newcommand{\GII}{G_{\mathrm{II}}}
\newcommand{\Heff}{H_{\mathrm{eff}}}
\newcommand{\HII}{H_{\mathrm{eff}}^{\mathrm{II}}}
\newcommand{\HI}{H_{\mathrm{eff}}^{\mathrm{I}}}
\newcommand{\Tr}{\operatorname{Tr}}
\DeclareRobustCommand{\appref}[2][sec:endmatter]{\hyperref[#1]{#2}}
\newcommand{\paperheading}[1]{\par\indent\phantomsection{\color{red}\itshape #1.}---\ignorespaces}
\newcommand{\appsec}[2]{\par\phantomsection\label{#1}\indent{\color{red}\itshape #2.}---\ignorespaces}

\begin{document}

\title{Time-Domain Quasiparticles from Complex-Frequency Excitation}

\author{Zhesen Yang}
\email[Corresponding author: ]{yangzs@xmu.edu.cn}
\affiliation{Department of Physics, Xiamen University, Xiamen 361005, Fujian Province, China}
\affiliation{Asia Pacific Center for Theoretical Physics, Pohang, Republic of Korea}
\author{Jiangping Hu}
\email[Corresponding author: ]{jphu@iphy.ac.cn}
\affiliation{Beijing National Laboratory for Condensed Matter Physics and Institute of Physics, Chinese Academy of Sciences, Beijing 100190, China}
\affiliation{New Cornerstone Science Laboratory, Beijing 100190, China}

\begin{abstract}
  All energy levels of a finite closed quantum system are real, hiding its decaying quasiparticles.
  Here we show that quasiparticles depend on both the Hamiltonian and the observation time scale: relative to a decaying drive (i.e., complex-frequency excitation), the response settles on metastable plateaus, each with its own time-domain quasiparticles, before the exact levels take over.
  In an interacting spin chain, such excitation reveals fine structure obscured by real-frequency driving.
  Our work establishes a new paradigm for studying quasiparticles, especially in strongly correlated systems.
\end{abstract}

\maketitle

\paperheading{Introduction}\label{sec:introduction}%
Quasiparticles provide the basic language of quantum many-body physics, reducing a vast number of degrees of freedom to a few excitations, each with an energy and a finite lifetime~\cite{Landau1957,Damascelli2003}.
In a closed system, however, every eigenvalue is real, so no eigenstate ever decays.
A quasiparticle is therefore spread over many eigenstates and decays as their phases drift apart~\cite{WeisskopfWigner1930,Friedrichs1948,Fano1961,Anderson1961,Fonda1978,Altshuler1997}.
Now suppose we know all the eigenvalues and eigenstates of a finite closed system, say from exact diagonalization.
They fix the dynamics completely, yet none of them is a quasiparticle by itself.
How, then, do we find the quasiparticles from them?

\begin{figure}[!t]
  \centering
  \includegraphics{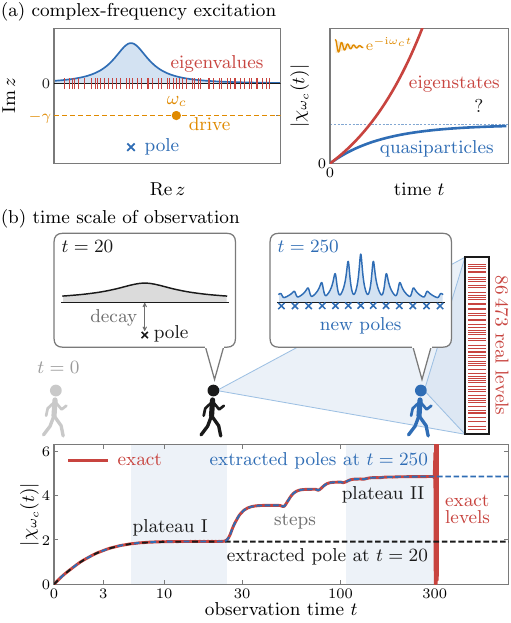}
  \caption{\label{fig:main}Complex-frequency excitation and the time scale of observation.
    (a)~Schematic: a decaying drive at $\omega_c=\omega-\ii\gamma$, and the response-to-drive ratio $|\chi_{\omega_c}(t)|$ predicted by eigenstates and by quasiparticles.
    (b)~Top: $|\chi_{\omega_c}(t)|$ versus $\omega=\mathrm{Re}\,\omega_c$ and the extracted poles (crosses) at $t=20$ and $250$.
    Bottom: $|\chi_{\omega_c}(t)|$ at $\omega_c=-0.025\ii$, exact and from all poles extracted at these times. Shading: plateaus, where the exact response lies within $5\%$ of the time-independent term of a dashed line [Eq.~\eqref{eq:chi}].}
\end{figure}

\begin{figure*}[t]
  \centering
  \includegraphics{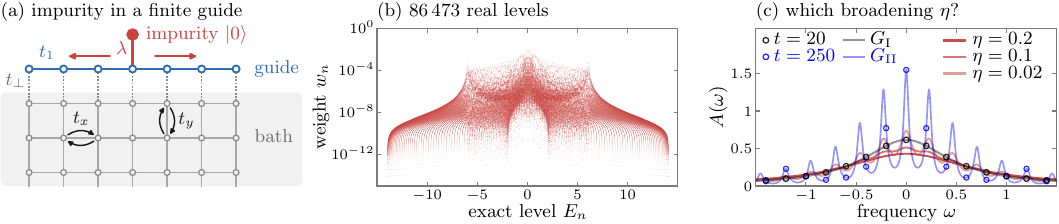}
  \caption{\label{fig:spectrum}Model, exact spectrum, and spectral function.
    (a)~Model of Eq.~\eqref{eq:H}.
    (b)~Even-parity exact levels $E_n$ and their weights $w_n$ on the impurity.
    (c)~Spectral function $A_\eta(\omega)$ for three broadenings $\eta$ (red), together with the response $-\mathrm{Im}\,\chi_{\omega_c}(t)/\pi$ at $\omega_c=\omega-\ii\gamma$ with $\gamma=0.025$ (circles) and the effective theories $-\mathrm{Im}\,\GI(\omega_c)/\pi$ [Eq.~\eqref{eq:routeI}] and $-\mathrm{Im}\,\GII(\omega_c)/\pi$ [Eq.~\eqref{eq:heff}] (lines).}
\end{figure*}

We look for quasiparticles because they should explain the dynamics, yet their predictions can contradict those of the exact eigenstates.
In the complex-frequency plane, exact eigenvalues lie on the real axis, whereas quasiparticles are poles below it.
Relative to a complex-frequency excitation~\cite{Baranov2017,Hinney2024,Kim2025}, here an exponentially decaying drive~\cite{Li2020VirtualPT,Gu2022,Guan2023Science,Kim2023PRX,Farhi2026,Guan2026NatPhys} [orange dot in Fig.~\ref{fig:main}(a)], the response effectively sees the real axis shifted down to the dashed line through this dot.
Modes below this line still decay, leaving a steady response~\cite{Kim2022,Li2025,Huang2026}, whereas modes above it grow~\cite{Xue2026}.
When this line lies between the eigenvalues and the poles, quasiparticles thus predict a steady response, whereas eigenstates predict a divergent one~\cite{Huang2026} [Fig.~\ref{fig:main}(a), right].
How, then, does a finite system actually respond, and how do quasiparticles determine its dynamics?

In this Letter, we show that what is missing in both questions is the time scale of observation.
By the energy-time uncertainty relation, waiting longer resolves finer energy scales~\cite{Micklitz2022}, like walking closer to an object [Fig.~\ref{fig:main}(b), top]: from afar, one sees a broad resonance, then many narrow ones, and finally the exact levels.
We demonstrate this for an impurity coupled to a finite guide and bath [Fig.~\ref{fig:spectrum}(a)], a closed system whose eigenvalues and eigenstates are all known.
Relative to a decaying drive [Fig.~\ref{fig:main}(b), bottom], the response shows two metastable plateaus, each with its own \emph{time-domain quasiparticles}~\cite{NoteTDQ}, before the exact levels take over and the response diverges.
Quasiparticles therefore depend not only on the Hamiltonian but also on the time scale of observation.\looseness=-1 %

We also show that a decaying drive helps us reveal such quasiparticles even in a closed interacting spin chain.
Compared with a real-frequency drive, which shows only broad peaks, it resolves much finer structure, because it probes closer to these poles.
We extract these quasiparticles directly from a short record of the time-domain response and find that they can predict the dynamics at later times.
Together, complex-frequency excitation and the concept of time-domain quasiparticles may thus open a direct route to effective theories of strongly correlated quantum systems.

\paperheading{Model and exact spectrum}\label{sec:model}%
To demonstrate how quasiparticles depend on the time scale of observation, we first consider a single-particle model~\cite{deVega2017,GonzalezTudela2017} realizable on classical wave platforms~\cite{Longhi2006,Vicencio2025}: a particle on the impurity $|0\rangle$ couples to the middle of a guide, whose sites couple to a two-dimensional bath [Fig.~\ref{fig:spectrum}(a)],
\begin{align}\label{eq:H}
  H&=\lambda|0\rangle\langle x_0|+t_1\sum_x|x\rangle\langle x{+}1|+t_\perp\sum_x|x\rangle\langle x,1|\nonumber\\
  &+\sum_{x,y}\bigl(t_x|x,y\rangle\langle x{+}1,y|+t_y|x,y\rangle\langle x,y{+}1|\bigr)+\mathrm{h.c.},
\end{align}
where $|x\rangle$ and $|x,y\rangle$ are the sites of the guide and the bath, with $1\le x\le L_x$, $1\le y\le L_y$, $x_0=(L_x+1)/2$, and all edges open.
We set $\hbar=k_{\mathrm B}=1$ throughout and, for this model, $\lambda=1.8$, $t_1=t_x=3$, $t_\perp=0.5$, $t_y=4$, $L_x=143$, and $L_y=1200$.
The retarded Green's function of the impurity reads, for $t>0$,
\begin{equation}\label{eq:G}
  G(t)=-\ii\langle0|\ee^{-\ii Ht}|0\rangle=-\ii\sum_nw_n\ee^{-\ii E_nt},
\end{equation}
with the exact levels $E_n$ and their weights $w_n=|\langle0|n\rangle|^2$.

The system has $171\,744$ exact eigenvalues.
Odd-parity eigenstates vanish at the middle site $x_0$ and thus decouple from the impurity, leaving $86\,473$ even-parity levels with nonzero weight $w_n$ [Fig.~\ref{fig:spectrum}(b)].
To reveal resonances from these discrete real levels, one usually broadens each level by a width $\eta$, which gives the spectral function $A_\eta(\omega)=-\mathrm{Im}\,G(\omega+\ii\eta)/\pi$~\cite{Weisse2006} of Fig.~\ref{fig:spectrum}(c).
In the range shown, it has one peak at $\eta=0.2$, three at $\eta=0.1$, and more than a dozen at $\eta=0.02$.
Which of these peaks, then, correspond to quasiparticles?

\begin{figure*}[t]
  \centering
  \includegraphics{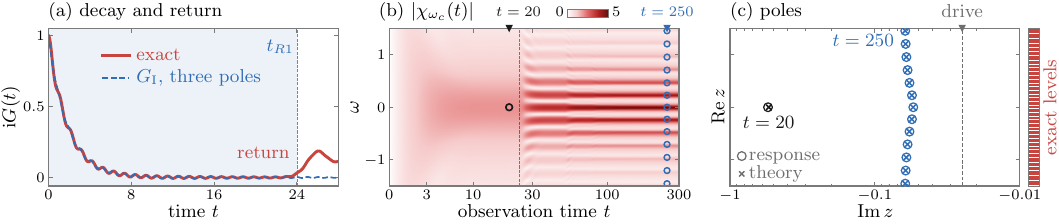}
  \caption{\label{fig:plateaus}Propagator decay, plateaus, and extracted quasiparticles.
    (a)~Exact impurity amplitude $\ii G(t)$ [Eq.~\eqref{eq:G}] and its three-pole approximation $\ii\GI(t)$ [Eq.~\eqref{eq:GIt}]; shading: $t<t_{R1}$.
    (b)~Response $|\chi_{\omega_c}(t)|$ versus $\omega=\mathrm{Re}\,\omega_c$ at $\gamma=0.025$, on the time axis of Fig.~\ref{fig:main}(b); dashed line: $t_{R1}$; circles: real parts of the poles extracted at $t=20$ and $t=250$.
    (c)~These poles in the complex plane (circles) and those of the effective theories (crosses): $z_1$ of $\GI$ [Eq.~\eqref{eq:GIt}] and the eigenvalues of $\Heff$ [Eq.~\eqref{eq:heff}]. The vertical axis shares $\omega$ with (b); dashed line: the drive, $\mathrm{Im}\,z=-\gamma$; right: every 110th exact level ($\mathrm{Im}\,z=0$).}
\end{figure*}

To answer this question, we recall that quasiparticles should govern the dynamics.
Using all the exact eigenvalues and eigenstates, we evaluate $G(t)$ from Eq.~\eqref{eq:G}, without any artificial broadening $\eta$, and plot $\ii G(t)$ in Fig.~\ref{fig:plateaus}(a).
Before the wave returns from the ends of the guide at $t_{R1}=(L_x+1)/2t_1=24$~\cite{NoteTR1}, it decays almost exponentially, with small oscillations.
To describe this decay, we follow the standard procedure of integrating out first the bath and then the guide~\cite{Feshbach1958,Feshbach1962,Rotter2009,Ashida2020}, treating both as infinite,
\begin{equation}\label{eq:routeI}
  H\xrightarrow{\textstyle\,\text{bath}\,}\HII(z)\xrightarrow{\textstyle\,\text{guide}\,}\HI(z),
\end{equation}
where $\HII(z)$ is the effective Hamiltonian of the impurity and the guide, and $\HI(z)$ that of the impurity alone (Supplemental Material~\cite{NoteSM}).
The resulting Green's function of the impurity, $\GI(z)=[z-\HI(z)]^{-1}$, reads in the time domain
\begin{align}\label{eq:GIt}
  \ii\GI(t)&=\ii\int\!\frac{\dd\omega}{2\pi}\,\frac{\ee^{-\ii\omega t}}{\omega-\HI(\omega)}\nonumber\\
  &\simeq R_1\ee^{-\Gamma_1t}+2R_2\ee^{-\Gamma_2t}\cos\omega_2t,
\end{align}
shown as the blue dashed line in Fig.~\ref{fig:plateaus}(a), with $\Gamma_1=0.541$, $R_1=0.993$, $\omega_2=6.02$, $\Gamma_2=0.062$, and $R_2=0.008$.
The oscillatory term comes from a weak pair of poles next to the van Hove singularities at the band edges $\pm2t_1$ of the guide~\cite{John1990,Lombardo2014,Calajo2016}, with $R_2\ll R_1$.
Near $\omega=0$, $\GI$ shows a single broad peak [gray curve in Fig.~\ref{fig:spectrum}(c)].
The decay is thus dominated by a single quasiparticle, the pole $z_1=-\ii\Gamma_1$.
Can this quasiparticle, however, govern the full response of the system to an external drive?

\paperheading{Plateaus and time-domain quasiparticles}\label{sec:cfe}%
To answer this question, we drive the impurity by a complex-frequency source $\ee^{-\ii\omega_c t}$ with $\omega_c=\omega-\ii\gamma$, switched on at $t=0$, and record the ratio $\chi_{\omega_c}(t)$ of the impurity amplitude to the source~\cite{Huang2026CFF,Huang2026},%
\begin{subequations}\label{eq:chi_both}
\begin{align}\label{eq:chi_exact}
  \chi_{\omega_c}(t)&=\int_0^t\!\dd s\,G(s)\,\ee^{\ii\omega_c s}\nonumber\\
  &=\sum_n\frac{w_n}{\omega_c-E_n}\Bigl[1-\ee^{\ii(\omega_c-E_n)t}\Bigr].
\end{align}
Just like Eq.~\eqref{eq:G}, this exact response is determined entirely by all real eigenvalues $E_n$ and weights $w_n$: because every term grows exponentially as $\ee^{\gamma t}$, no steady behavior is visible from Eq.~\eqref{eq:chi_exact} itself.
By contrast, replacing $G$ by the pole expansion~\cite{Ching1998,Lalanne2018} of $\GI$ in Eq.~\eqref{eq:GIt}, with poles $z_1=-\ii\Gamma_1$ and $z_{2,3}=\pm\omega_2-\ii\Gamma_2$, yields
\begin{equation}\label{eq:chi}
  \chi_{\omega_c}(t)\simeq\sum_j\frac{R_j}{\omega_c-z_j}\Bigl[1-\ee^{\ii(\omega_c-z_j)t}\Bigr],
\end{equation}
\end{subequations}%
whose transients decay as $\ee^{-(\Gamma_j-\gamma)t}$ whenever $\gamma<\Gamma_j=-\mathrm{Im}\,z_j$, predicting a steady response $\simeq\GI(\omega_c)$ at long times.
What, then, is the actual response at a complex frequency?

The lower panel of Fig.~\ref{fig:main}(b) shows the exact response at $\omega_c=-0.025\ii$.
It first settles on plateau I, at the predicted $|\GI(\omega_c)|$, and then climbs ever smaller steps~\cite{NoteSteps} onto plateau II.
Plateau I ends at $t_{R1}$, when the wave returns from the ends of the guide, and plateau II at $t_{R2}=L_y/t_y=300$, when it returns from the far edge of the bath.
After $t_{R2}$, the response diverges.
Both predictions thus hold, but at different times.
Scanning $\omega=\mathrm{Re}\,\omega_c$ at fixed $\gamma=0.025$ reveals the same evolution [Fig.~\ref{fig:plateaus}(b)]: a single broad resonance on plateau I splits into a comb of narrow peaks on plateau II; the slices $-\mathrm{Im}\,\chi_{\omega_c}(t)/\pi$ at $t=20$ and $t=250$ are shown as circles in Fig.~\ref{fig:spectrum}(c).

To understand plateau II, recall the picture of Fig.~\ref{fig:main}(b) (top): once the emitted wave has reflected from the ends of the guide~\cite{Tufarelli2014,Krimer2014}, the observer resolves the finite guide together with the impurity.
Integrating out only the bath [Eq.~\eqref{eq:routeI}], with the guide kept finite, gives
\begin{equation}\label{eq:GII}
  \GII(z)=\langle0|\,[z-\HII(z)]^{-1}\,|0\rangle.
\end{equation}
In the non-Hermitian approximation (Supplemental Material~\cite{NoteSM}), $\HII(z)$ becomes
\begin{align}\label{eq:heff}
  \Heff={}&\Bigl(\lambda|0\rangle\langle x_0|+t_1\sum_x|x\rangle\langle x{+}1|+\mathrm{h.c.}\Bigr)\nonumber\\
  &-\ii\kappa\sum_x|x\rangle\langle x|,
\end{align}
a non-Hermitian Hamiltonian with uniform bath-leakage rate $\kappa=t_\perp^2/\sqrt{t_y^2-t_\perp^2}=0.063$.
Its $73$ even-parity eigenvalues $z_j$ are the poles of $\GII(z)\simeq\sum_jR_j/(z-z_j)$.
Within about $1\%$, $\GI(\omega_c)$ and $\GII(\omega_c)$ reproduce the exact response at $t=20$ and $t=250$, respectively [lines and circles in Fig.~\ref{fig:spectrum}(c)].
As the observation time grows, the first quasiparticle $z_1$ is not joined by additional ones.
Rather, it disappears, dissolving into a comb of closely spaced, long-lived quasiparticle poles [crosses in Fig.~\ref{fig:plateaus}(c)], which share its weight~\cite{BixonJortner1968}.
Here, we derived $\GI$ and $\GII$ analytically because the model is solvable in the thermodynamic limit $L_y\to\infty$.
In general, can we extract these time-domain quasiparticles directly from the response signal alone?{\tolerance=1500\looseness=-1\par}%

\begin{figure*}[t]
  \centering
  \includegraphics{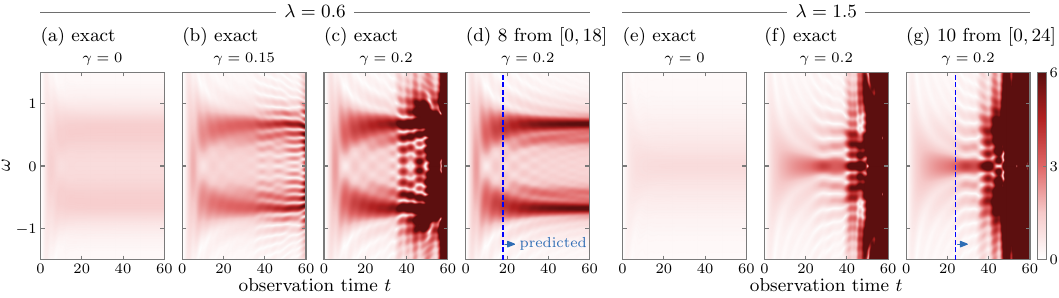}
  \caption{\label{fig:chain}Stages and quasiparticles of an interacting spin chain at two second-neighbor couplings $\lambda$.
    (a)--(c), (e), (f)~Exact response $|\chi_{\omega_c}(t)|/\chi_0$ versus $\omega=\mathrm{Re}\,\omega_c$ under a real-frequency drive ($\gamma=0$) and under decaying drives.
    (d), (g)~Response of the quasiparticles extracted from the record up to the dashed line [(d)~eight, $t=18$; (g)~ten, $t=24$], extrapolated to $t=60$.}
\end{figure*}

\paperheading{Extracting quasiparticles from the response}\label{sec:tdq}%
This question matters because the derivations above started by choosing which degrees of freedom to keep: the impurity for $\GI$, and the impurity and the guide for $\GII$.
In strongly correlated systems, this choice is often the hardest step: one does not know in advance which ones to keep.

The example above suggests a possible approach.
Consider a time-domain signal $X(s)$, computed numerically or measured in experiments, which may be a number, a vector, or a matrix, such as an expectation value, a wave function, or a Green's function.
Up to the observation time $t$, we write it as a sum of exponentials, one for each quasiparticle pole,
\begin{equation}\label{eq:psi}
  X(s)\simeq\sum_{l=1}^{m(t)}R_l(t)\,\ee^{-\ii z_l(t)s},\qquad 0\le s\le t,
\end{equation}
whose positions $z_l$, residues $R_l$, and even the number $m$ change with $t$.
To extract the poles, we sample $X(s)\,\ee^{\gamma s}$ at equal time steps $h$ over the whole record $[0,t]$ and arrange the samples $y_a$ in a Hankel matrix, $Y_{ab}=y_{a+b}$~\cite{HoKalman1966,Kung1983,RoyKailath1989,HuaSarkar1990,Mandelshtam1997,Banuls2020,Erpenbeck2026}.
For a scalar sum of $m$ exponentials, this matrix has only $m$ nonzero singular values.
We therefore keep its $m$ largest singular values and discard the rest.
A shift by one time step acts on the corresponding singular vectors as an $m\times m$ matrix, whose eigenvalues $\ee^{(\gamma-\ii z_l)h}$ give the $z_l$.
A linear fit then gives the $R_l$~\cite{NoteSampling,NoteSM}.

We first test this method on the impurity model, where the answer is known, taking $X=\ii G$ of Eq.~\eqref{eq:G}.
At $t=20$, keeping only one singular value ($m=1$) gives a single pole, $z=-0.547\ii$, within about $1\%$ of $z_1$.
At $t=250$, keeping $73$ singular values~\cite{NoteM71} gives the comb, which near $\omega=0$ agrees with the eigenvalues of $\Heff$ within $4\times10^{-4}$ [circles and crosses in Fig.~\ref{fig:plateaus}(c)].
This difference is the error of the non-Hermitian approximation: the same poles agree with those of $\GII$ itself, Eq.~\eqref{eq:GII}, within $10^{-6}$.
All $73$ poles together reproduce the whole record back to $t=0$, plateau I and every step included, and predict the response until $t_{R2}$ [Fig.~\ref{fig:main}(b), bottom].
At $t=20$, the record is simply too short to resolve them [Fig.~\ref{fig:main}(b), top].
In a many-body system, neither the quasiparticles nor their number is known in advance.
Can complex-frequency excitation, combined with this method, reveal them?{\tolerance=1500\looseness=-1\par}%

\paperheading{Many-body quasiparticles}\label{sec:chain}%
To answer this question, we consider a closed periodic spin-$1/2$ chain of $L=16$ sites~\cite{Herbrych2012,Bertini2021},
\begin{equation}\label{eq:xxz}
  H=\sum_j\Bigl(S^x_jS^x_{j+1}+S^y_jS^y_{j+1}+\tfrac12S^z_jS^z_{j+1}+\lambda S^z_jS^z_{j+2}\Bigr).
\end{equation}
As with the impurity, we drive the chain at a complex frequency~\cite{Huang2026}: at $t=0$, we switch on a field that varies in space as $\cos(kj)$, with $k=\pi/4$, and oscillates in time with a decaying amplitude,
\begin{equation}\label{eq:field}
  H(t)=H-\frac{L}{2}f(t)\,n_k,\qquad f(t)=f_0\,\ee^{-\gamma t}\cos\omega t,
\end{equation}
where $n_k=(2/L)\sum_j\cos(kj)\,S^z_j$.
This field, the real part of $f_0\,\ee^{-\ii\omega_ct}$ with $\omega_c=\omega-\ii\gamma$, induces a spin-density wave $\langle n_k(t)\rangle$ with the same wave number.
In linear response, this wave is determined by the complex response $\chi_{\omega_c}(t)$~\cite{Huang2026CFF,Yang2025CFF}, defined, as in Eq.~\eqref{eq:chi_exact}, by the retarded correlation function of $n_k$,
\begin{align}\label{eq:response}
  \langle n_k(t)\rangle&\simeq\mathrm{Re}\bigl[\chi_{\omega_c}(t)\,f_0\,\ee^{-\ii\omega_ct}\bigr],\nonumber\\
  \chi_{\omega_c}(t)&=\frac{\ii L}{2}\int_0^t\!\dd s\,\bigl\langle[n_k(s),n_k]\bigr\rangle\,\ee^{\ii\omega_cs},
\end{align}
where $\langle\cdots\rangle=\Tr[\ee^{-\beta H}\cdots]/\Tr[\ee^{-\beta H}]$ is the average over the initial thermal state at temperature $1/\beta$.
Exact diagonalization gives this response exactly, but it depends on temperature.
To define a temperature-independent quantity, we take the high-temperature limit, where $\chi_{\omega_c}$ and the static response $\chi_0=\beta/4$ are both proportional to $\beta$.
Their ratio,
\begin{equation}\label{eq:GC}
  \frac{\chi_{\omega_c}(t)}{\chi_0}=\sum_{\mu\nu}\frac{w_{\mu\nu}\,\Omega_{\mu\nu}}{\Omega_{\mu\nu}-\omega_c}\Bigl[1-\ee^{\ii(\omega_c-\Omega_{\mu\nu})t}\Bigr],
\end{equation}
no longer contains $\beta$: the Boltzmann factor $\ee^{-\beta H}$ has dropped out (\appref[app:kubo]{End Matter}).
As in Eq.~\eqref{eq:chi_exact}, all energies are real: the sum runs over all pairs of many-body eigenstates $|\mu\rangle$ and $|\nu\rangle$, with $\Omega_{\mu\nu}=E_\nu-E_\mu$ and weights $w_{\mu\nu}=|\langle\mu|n_k|\nu\rangle|^2/\Tr[n_k^2]$.

Figure~\ref{fig:chain} shows the exact response at two interaction strengths, beginning with $\lambda=0.6$.
Under a real-frequency drive ($\gamma=0$), only two broad peaks appear, and they no longer change after $t\simeq20$ [Fig.~\ref{fig:chain}(a)].
The real axis lies too far from the quasiparticle poles to resolve anything finer.
A decaying drive shifts this axis toward the poles, which narrows a resonance of width $\Gamma$ toward $\Gamma-\gamma$.
As $\gamma$ increases, distinct stages emerge [Figs.~\ref{fig:chain}(b) and \ref{fig:chain}(c)]: first the two peaks sharpen and grow, and then fringes appear and the response diverges.
At real frequencies, these stages stay hidden.
Which quasiparticles govern this response?

To find out, we use that a single record, the correlation function $C(s)=\Tr[n_k(s)n_k]/\Tr[n_k^2]=\sum_{\mu\nu}w_{\mu\nu}\,\ee^{-\ii\Omega_{\mu\nu}s}$, fixes the response at every $\omega_c$ [Eq.~\eqref{eq:GC}].
We extract the quasiparticles~\cite{Prosen2002,Mori2024,Znidaric2024,Jacoby2025,Duh2026} from its part up to $t=18$ [dashed line in Fig.~\ref{fig:chain}(d)], as we did for the impurity [Eq.~\eqref{eq:psi}], and then extrapolate~\cite{Erpenbeck2026,White2008,Barthel2009}.
Although the exact response involves all $2^{16}$ eigenstates, a few quasiparticles reproduce it and even predict how it continues: Figs.~\ref{fig:chain}(c) and \ref{fig:chain}(d) agree within $5\%$~\cite{NoteSampling} up to $t\simeq32$.
At later times, the response of the finite chain diverges, as in the impurity model.
The two peaks come from the oscillating pair of quasiparticles with the largest residues, at $z\simeq{\pm0.68-0.25\ii}$: the spin-density wave oscillates as it decays.
What happens to it when the interaction becomes stronger?

At $\lambda=1.5$, a single peak at $\omega=0$ replaces the two [Fig.~\ref{fig:chain}(e)], and a decaying drive again sharpens it [Fig.~\ref{fig:chain}(f)].
Quasiparticles extracted from the record up to $t=24$ again predict the later response, within $5\%$ until $t\simeq32$ [Fig.~\ref{fig:chain}(g)].
Those behind this peak now lie on the imaginary axis, the one with the largest residue at $z\simeq-0.4\ii$.
The stronger interaction has thus turned an oscillating spin-density wave into a purely relaxing one.
Complex-frequency excitation makes the quasiparticles of a many-body system visible, and the extraction identifies them.
They offer a natural starting point for both microscopic and phenomenological theories of its dynamics.

\paperheading{Summary and discussion}\label{sec:discussion}%
In summary, we have shown that the quasiparticles of a closed quantum system depend not only on its Hamiltonian but also on the time scale of observation.
For example, in the impurity model, a single short-lived quasiparticle gives way to $73$ long-lived ones as the observation time grows.
The longer one observes, the finer the energy resolution, and the more degrees of freedom are needed to describe the full dynamics.
On the time scales accessible in experiments, however, a few degrees of freedom may suffice, even for a many-body system.
This offers a microscopic origin of quasiparticles.
It also raises an important question: can one develop a time-domain renormalization group theory that systematically extracts the dominant quasiparticles at each time scale?

In the interacting spin chain, the new physics again comes from energy resolution.
A real-frequency drive stays far from the quasiparticle poles and cannot resolve their details.
As the drive is continued to complex frequencies, it comes ever closer to these poles, so that their fine structure becomes visible within the available observation time.
Complex-frequency excitation thus provides new insight into the quasiparticles of quantum many-body systems.
This is especially important for strongly correlated systems, because the extraction is nonperturbative: it requires no expansion in the interaction.
Combined with tensor networks~\cite{White2008,Barthel2009} or dynamical mean-field theory~\cite{Georges1996,Aoki2014}, it can in principle identify the quasiparticles that determine a physical process, provided that the corresponding signal is computed accurately enough.
Finally, we emphasize that this approach is not limited to linear response and can also be applied to general nonequilibrium dynamics.

\paperheading{AI Use Disclosure}The authors used the AI assistants Claude Opus~5.5 and Claude Fable~5.2 (Anthropic), Codex with GPT-6.3-Astra (OpenAI), and Gemini~4 Neon and Gemini~4 Carbon (Google) to help derive and check the equations, write and check the numerical code and the scripts that plot the figures, find and check references, and draft, edit, and review the manuscript.
The numerical results were tested against independent calculations~\cite{NoteSM}.
The authors directed this work, verified all results, and take full responsibility for the content.

\paperheading{Data availability}The data that support the findings of this article were generated by numerical calculations.
The source code, the parameters, and the exact data are provided in the Supplemental Material~\cite{NoteSM}.

\bibliography{references}

\begin{thebibliography}{79}%
\makeatletter
\providecommand \@ifxundefined [1]{%
 \@ifx{#1\undefined}
}%
\providecommand \@ifnum [1]{%
 \ifnum #1\expandafter \@firstoftwo
 \else \expandafter \@secondoftwo
 \fi
}%
\providecommand \@ifx [1]{%
 \ifx #1\expandafter \@firstoftwo
 \else \expandafter \@secondoftwo
 \fi
}%
\providecommand \natexlab [1]{#1}%
\providecommand \enquote  [1]{``#1''}%
\providecommand \bibnamefont  [1]{#1}%
\providecommand \bibfnamefont [1]{#1}%
\providecommand \citenamefont [1]{#1}%
\providecommand \href@noop [0]{\@secondoftwo}%
\providecommand \href [0]{\begingroup \@sanitize@url \@href}%
\providecommand \@href[1]{\@@startlink{#1}\@@href}%
\providecommand \@@href[1]{\endgroup#1\@@endlink}%
\providecommand \@sanitize@url [0]{\catcode `\\12\catcode `\$12\catcode
  `\&12\catcode `\#12\catcode `\^12\catcode `\_12\catcode `\%12\relax}%
\providecommand \@@startlink[1]{}%
\providecommand \@@endlink[0]{}%
\providecommand \url  [0]{\begingroup\@sanitize@url \@url }%
\providecommand \@url [1]{\endgroup\@href {#1}{\urlprefix }}%
\providecommand \urlprefix  [0]{URL }%
\providecommand \Eprint [0]{\href }%
\providecommand \doibase [0]{https://doi.org/}%
\providecommand \selectlanguage [0]{\@gobble}%
\providecommand \bibinfo  [0]{\@secondoftwo}%
\providecommand \bibfield  [0]{\@secondoftwo}%
\providecommand \translation [1]{[#1]}%
\providecommand \BibitemOpen [0]{}%
\providecommand \bibitemStop [0]{}%
\providecommand \bibitemNoStop [0]{.\EOS\space}%
\providecommand \EOS [0]{\spacefactor3000\relax}%
\providecommand \BibitemShut  [1]{\csname bibitem#1\endcsname}%
\let\auto@bib@innerbib\@empty
\bibitem [{\citenamefont {Landau}(1957)}]{Landau1957}%
  \BibitemOpen
  \bibfield  {author} {\bibinfo {author} {\bibfnamefont {L.~D.}\ \bibnamefont
  {Landau}},\ }\bibfield  {title} {\bibinfo {title} {The theory of a {Fermi}
  liquid},\ }\href@noop {} {\bibfield  {journal} {\bibinfo  {journal} {Sov.
  Phys. JETP}\ }\textbf {\bibinfo {volume} {3}},\ \bibinfo {pages} {920}
  (\bibinfo {year} {1957})},\ \bibinfo {note} {[Zh. Eksp. Teor. Fiz. {\bf 30},
  1058--1064 (1956)]}\BibitemShut {NoStop}%
\bibitem [{\citenamefont {Damascelli}\ \emph {et~al.}(2003)\citenamefont
  {Damascelli}, \citenamefont {Hussain},\ and\ \citenamefont
  {Shen}}]{Damascelli2003}%
  \BibitemOpen
  \bibfield  {author} {\bibinfo {author} {\bibfnamefont {A.}~\bibnamefont
  {Damascelli}}, \bibinfo {author} {\bibfnamefont {Z.}~\bibnamefont
  {Hussain}},\ and\ \bibinfo {author} {\bibfnamefont {Z.-X.}\ \bibnamefont
  {Shen}},\ }\bibfield  {title} {\bibinfo {title} {Angle-resolved photoemission
  studies of the cuprate superconductors},\ }\href
  {https://doi.org/10.1103/RevModPhys.75.473} {\bibfield  {journal} {\bibinfo
  {journal} {Rev. Mod. Phys.}\ }\textbf {\bibinfo {volume} {75}},\ \bibinfo
  {pages} {473} (\bibinfo {year} {2003})}\BibitemShut {NoStop}%
\bibitem [{\citenamefont {Weisskopf}\ and\ \citenamefont
  {Wigner}(1930)}]{WeisskopfWigner1930}%
  \BibitemOpen
  \bibfield  {author} {\bibinfo {author} {\bibfnamefont {V.}~\bibnamefont
  {Weisskopf}}\ and\ \bibinfo {author} {\bibfnamefont {E.}~\bibnamefont
  {Wigner}},\ }\bibfield  {title} {\bibinfo {title} {Berechnung der
  nat{\"u}rlichen {L}inienbreite auf {G}rund der {D}iracschen {L}ichttheorie},\
  }\href {https://doi.org/10.1007/BF01336768} {\bibfield  {journal} {\bibinfo
  {journal} {Z. Phys.}\ }\textbf {\bibinfo {volume} {63}},\ \bibinfo {pages}
  {54} (\bibinfo {year} {1930})}\BibitemShut {NoStop}%
\bibitem [{\citenamefont {Friedrichs}(1948)}]{Friedrichs1948}%
  \BibitemOpen
  \bibfield  {author} {\bibinfo {author} {\bibfnamefont {K.~O.}\ \bibnamefont
  {Friedrichs}},\ }\bibfield  {title} {\bibinfo {title} {On the perturbation of
  continuous spectra},\ }\href {https://doi.org/10.1002/cpa.3160010404}
  {\bibfield  {journal} {\bibinfo  {journal} {Commun. Pure Appl. Math.}\
  }\textbf {\bibinfo {volume} {1}},\ \bibinfo {pages} {361} (\bibinfo {year}
  {1948})}\BibitemShut {NoStop}%
\bibitem [{\citenamefont {Fano}(1961)}]{Fano1961}%
  \BibitemOpen
  \bibfield  {author} {\bibinfo {author} {\bibfnamefont {U.}~\bibnamefont
  {Fano}},\ }\bibfield  {title} {\bibinfo {title} {Effects of configuration
  interaction on intensities and phase shifts},\ }\href
  {https://doi.org/10.1103/PhysRev.124.1866} {\bibfield  {journal} {\bibinfo
  {journal} {Phys. Rev.}\ }\textbf {\bibinfo {volume} {124}},\ \bibinfo {pages}
  {1866} (\bibinfo {year} {1961})}\BibitemShut {NoStop}%
\bibitem [{\citenamefont {Anderson}(1961)}]{Anderson1961}%
  \BibitemOpen
  \bibfield  {author} {\bibinfo {author} {\bibfnamefont {P.~W.}\ \bibnamefont
  {Anderson}},\ }\bibfield  {title} {\bibinfo {title} {Localized magnetic
  states in metals},\ }\href {https://doi.org/10.1103/PhysRev.124.41}
  {\bibfield  {journal} {\bibinfo  {journal} {Phys. Rev.}\ }\textbf {\bibinfo
  {volume} {124}},\ \bibinfo {pages} {41} (\bibinfo {year} {1961})}\BibitemShut
  {NoStop}%
\bibitem [{\citenamefont {Fonda}\ \emph {et~al.}(1978)\citenamefont {Fonda},
  \citenamefont {Ghirardi},\ and\ \citenamefont {Rimini}}]{Fonda1978}%
  \BibitemOpen
  \bibfield  {author} {\bibinfo {author} {\bibfnamefont {L.}~\bibnamefont
  {Fonda}}, \bibinfo {author} {\bibfnamefont {G.~C.}\ \bibnamefont
  {Ghirardi}},\ and\ \bibinfo {author} {\bibfnamefont {A.}~\bibnamefont
  {Rimini}},\ }\bibfield  {title} {\bibinfo {title} {Decay theory of unstable
  quantum systems},\ }\href {https://doi.org/10.1088/0034-4885/41/4/003}
  {\bibfield  {journal} {\bibinfo  {journal} {Rep. Prog. Phys.}\ }\textbf
  {\bibinfo {volume} {41}},\ \bibinfo {pages} {587} (\bibinfo {year}
  {1978})}\BibitemShut {NoStop}%
\bibitem [{\citenamefont {Altshuler}\ \emph {et~al.}(1997)\citenamefont
  {Altshuler}, \citenamefont {Gefen}, \citenamefont {Kamenev},\ and\
  \citenamefont {Levitov}}]{Altshuler1997}%
  \BibitemOpen
  \bibfield  {author} {\bibinfo {author} {\bibfnamefont {B.~L.}\ \bibnamefont
  {Altshuler}}, \bibinfo {author} {\bibfnamefont {Y.}~\bibnamefont {Gefen}},
  \bibinfo {author} {\bibfnamefont {A.}~\bibnamefont {Kamenev}},\ and\ \bibinfo
  {author} {\bibfnamefont {L.~S.}\ \bibnamefont {Levitov}},\ }\bibfield
  {title} {\bibinfo {title} {Quasiparticle lifetime in a finite system: A
  nonperturbative approach},\ }\href
  {https://doi.org/10.1103/PhysRevLett.78.2803} {\bibfield  {journal} {\bibinfo
   {journal} {Phys. Rev. Lett.}\ }\textbf {\bibinfo {volume} {78}},\ \bibinfo
  {pages} {2803} (\bibinfo {year} {1997})}\BibitemShut {NoStop}%
\bibitem [{\citenamefont {Baranov}\ \emph {et~al.}(2017)\citenamefont
  {Baranov}, \citenamefont {Krasnok},\ and\ \citenamefont
  {Al{\`u}}}]{Baranov2017}%
  \BibitemOpen
  \bibfield  {author} {\bibinfo {author} {\bibfnamefont {D.~G.}\ \bibnamefont
  {Baranov}}, \bibinfo {author} {\bibfnamefont {A.}~\bibnamefont {Krasnok}},\
  and\ \bibinfo {author} {\bibfnamefont {A.}~\bibnamefont {Al{\`u}}},\
  }\bibfield  {title} {\bibinfo {title} {Coherent virtual absorption based on
  complex zero excitation for ideal light capturing},\ }\href
  {https://doi.org/10.1364/OPTICA.4.001457} {\bibfield  {journal} {\bibinfo
  {journal} {Optica}\ }\textbf {\bibinfo {volume} {4}},\ \bibinfo {pages}
  {1457} (\bibinfo {year} {2017})}\BibitemShut {NoStop}%
\bibitem [{\citenamefont {Hinney}\ \emph {et~al.}(2024)\citenamefont {Hinney},
  \citenamefont {Kim}, \citenamefont {Flatt}, \citenamefont {Datta},
  \citenamefont {Al{\`u}},\ and\ \citenamefont {Lipson}}]{Hinney2024}%
  \BibitemOpen
  \bibfield  {author} {\bibinfo {author} {\bibfnamefont {J.}~\bibnamefont
  {Hinney}}, \bibinfo {author} {\bibfnamefont {S.}~\bibnamefont {Kim}},
  \bibinfo {author} {\bibfnamefont {G.~J.~K.}\ \bibnamefont {Flatt}}, \bibinfo
  {author} {\bibfnamefont {I.}~\bibnamefont {Datta}}, \bibinfo {author}
  {\bibfnamefont {A.}~\bibnamefont {Al{\`u}}},\ and\ \bibinfo {author}
  {\bibfnamefont {M.}~\bibnamefont {Lipson}},\ }\bibfield  {title} {\bibinfo
  {title} {Efficient excitation and control of integrated photonic circuits
  with virtual critical coupling},\ }\href
  {https://doi.org/10.1038/s41467-024-46908-2} {\bibfield  {journal} {\bibinfo
  {journal} {Nat. Commun.}\ }\textbf {\bibinfo {volume} {15}},\ \bibinfo
  {pages} {2741} (\bibinfo {year} {2024})}\BibitemShut {NoStop}%
\bibitem [{\citenamefont {Kim}\ \emph {et~al.}(2025)\citenamefont {Kim},
  \citenamefont {Krasnok},\ and\ \citenamefont {Al{\`u}}}]{Kim2025}%
  \BibitemOpen
  \bibfield  {author} {\bibinfo {author} {\bibfnamefont {S.}~\bibnamefont
  {Kim}}, \bibinfo {author} {\bibfnamefont {A.}~\bibnamefont {Krasnok}},\ and\
  \bibinfo {author} {\bibfnamefont {A.}~\bibnamefont {Al{\`u}}},\ }\bibfield
  {title} {\bibinfo {title} {Complex-frequency excitations in photonics and
  wave physics},\ }\href {https://doi.org/10.1126/science.ado4128} {\bibfield
  {journal} {\bibinfo  {journal} {Science}\ }\textbf {\bibinfo {volume}
  {387}},\ \bibinfo {pages} {eado4128} (\bibinfo {year} {2025})}\BibitemShut
  {NoStop}%
\bibitem [{\citenamefont {Li}\ \emph {et~al.}(2020)\citenamefont {Li},
  \citenamefont {Mekawy}, \citenamefont {Krasnok},\ and\ \citenamefont
  {Al{\`u}}}]{Li2020VirtualPT}%
  \BibitemOpen
  \bibfield  {author} {\bibinfo {author} {\bibfnamefont {H.}~\bibnamefont
  {Li}}, \bibinfo {author} {\bibfnamefont {A.}~\bibnamefont {Mekawy}}, \bibinfo
  {author} {\bibfnamefont {A.}~\bibnamefont {Krasnok}},\ and\ \bibinfo {author}
  {\bibfnamefont {A.}~\bibnamefont {Al{\`u}}},\ }\bibfield  {title} {\bibinfo
  {title} {Virtual parity-time symmetry},\ }\href
  {https://doi.org/10.1103/PhysRevLett.124.193901} {\bibfield  {journal}
  {\bibinfo  {journal} {Phys. Rev. Lett.}\ }\textbf {\bibinfo {volume} {124}},\
  \bibinfo {pages} {193901} (\bibinfo {year} {2020})}\BibitemShut {NoStop}%
\bibitem [{\citenamefont {Gu}\ \emph {et~al.}(2022)\citenamefont {Gu},
  \citenamefont {Gao}, \citenamefont {Xue}, \citenamefont {Li}, \citenamefont
  {Su},\ and\ \citenamefont {Zhu}}]{Gu2022}%
  \BibitemOpen
  \bibfield  {author} {\bibinfo {author} {\bibfnamefont {Z.}~\bibnamefont
  {Gu}}, \bibinfo {author} {\bibfnamefont {H.}~\bibnamefont {Gao}}, \bibinfo
  {author} {\bibfnamefont {H.}~\bibnamefont {Xue}}, \bibinfo {author}
  {\bibfnamefont {J.}~\bibnamefont {Li}}, \bibinfo {author} {\bibfnamefont
  {Z.}~\bibnamefont {Su}},\ and\ \bibinfo {author} {\bibfnamefont
  {J.}~\bibnamefont {Zhu}},\ }\bibfield  {title} {\bibinfo {title} {Transient
  non-{Hermitian} skin effect},\ }\href
  {https://doi.org/10.1038/s41467-022-35448-2} {\bibfield  {journal} {\bibinfo
  {journal} {Nat. Commun.}\ }\textbf {\bibinfo {volume} {13}},\ \bibinfo
  {pages} {7668} (\bibinfo {year} {2022})}\BibitemShut {NoStop}%
\bibitem [{\citenamefont {Guan}\ \emph {et~al.}(2023)\citenamefont {Guan},
  \citenamefont {Guo}, \citenamefont {Zeng}, \citenamefont {Zhang},
  \citenamefont {Nie}, \citenamefont {Ma}, \citenamefont {Dai}, \citenamefont
  {Pendry}, \citenamefont {Zhang},\ and\ \citenamefont
  {Zhang}}]{Guan2023Science}%
  \BibitemOpen
  \bibfield  {author} {\bibinfo {author} {\bibfnamefont {F.}~\bibnamefont
  {Guan}}, \bibinfo {author} {\bibfnamefont {X.}~\bibnamefont {Guo}}, \bibinfo
  {author} {\bibfnamefont {K.}~\bibnamefont {Zeng}}, \bibinfo {author}
  {\bibfnamefont {S.}~\bibnamefont {Zhang}}, \bibinfo {author} {\bibfnamefont
  {Z.}~\bibnamefont {Nie}}, \bibinfo {author} {\bibfnamefont {S.}~\bibnamefont
  {Ma}}, \bibinfo {author} {\bibfnamefont {Q.}~\bibnamefont {Dai}}, \bibinfo
  {author} {\bibfnamefont {J.}~\bibnamefont {Pendry}}, \bibinfo {author}
  {\bibfnamefont {X.}~\bibnamefont {Zhang}},\ and\ \bibinfo {author}
  {\bibfnamefont {S.}~\bibnamefont {Zhang}},\ }\bibfield  {title} {\bibinfo
  {title} {Overcoming losses in superlenses with synthetic waves of complex
  frequency},\ }\href {https://doi.org/10.1126/science.adi1267} {\bibfield
  {journal} {\bibinfo  {journal} {Science}\ }\textbf {\bibinfo {volume}
  {381}},\ \bibinfo {pages} {766} (\bibinfo {year} {2023})}\BibitemShut
  {NoStop}%
\bibitem [{\citenamefont {Kim}\ \emph {et~al.}(2023)\citenamefont {Kim},
  \citenamefont {Peng}, \citenamefont {Yves},\ and\ \citenamefont
  {Al{\`u}}}]{Kim2023PRX}%
  \BibitemOpen
  \bibfield  {author} {\bibinfo {author} {\bibfnamefont {S.}~\bibnamefont
  {Kim}}, \bibinfo {author} {\bibfnamefont {Y.-G.}\ \bibnamefont {Peng}},
  \bibinfo {author} {\bibfnamefont {S.}~\bibnamefont {Yves}},\ and\ \bibinfo
  {author} {\bibfnamefont {A.}~\bibnamefont {Al{\`u}}},\ }\bibfield  {title}
  {\bibinfo {title} {Loss compensation and superresolution in metamaterials
  with excitations at complex frequencies},\ }\href
  {https://doi.org/10.1103/PhysRevX.13.041024} {\bibfield  {journal} {\bibinfo
  {journal} {Phys. Rev. X}\ }\textbf {\bibinfo {volume} {13}},\ \bibinfo
  {pages} {041024} (\bibinfo {year} {2023})}\BibitemShut {NoStop}%
\bibitem [{\citenamefont {Farhi}\ \emph {et~al.}(2026)\citenamefont {Farhi},
  \citenamefont {Hershkovitz}, \citenamefont {Al{\`u}},\ and\ \citenamefont
  {Suchowski}}]{Farhi2026}%
  \BibitemOpen
  \bibfield  {author} {\bibinfo {author} {\bibfnamefont {A.}~\bibnamefont
  {Farhi}}, \bibinfo {author} {\bibfnamefont {D.}~\bibnamefont {Hershkovitz}},
  \bibinfo {author} {\bibfnamefont {A.}~\bibnamefont {Al{\`u}}},\ and\ \bibinfo
  {author} {\bibfnamefont {H.}~\bibnamefont {Suchowski}},\ }\bibfield  {title}
  {\bibinfo {title} {Time-domain excitation of finite-lifetime resonances and
  their exceptional points},\ }\href {https://doi.org/10.1103/vkwr-kgj9}
  {\bibfield  {journal} {\bibinfo  {journal} {Phys. Rev. A}\ }\textbf {\bibinfo
  {volume} {114}},\ \bibinfo {pages} {033518} (\bibinfo {year}
  {2026})}\BibitemShut {NoStop}%
\bibitem [{\citenamefont {Guan}\ \emph {et~al.}(2026)\citenamefont {Guan},
  \citenamefont {Lin}, \citenamefont {Chen}, \citenamefont {Wen}, \citenamefont
  {Li},\ and\ \citenamefont {Zhang}}]{Guan2026NatPhys}%
  \BibitemOpen
  \bibfield  {author} {\bibinfo {author} {\bibfnamefont {F.}~\bibnamefont
  {Guan}}, \bibinfo {author} {\bibfnamefont {Z.}~\bibnamefont {Lin}}, \bibinfo
  {author} {\bibfnamefont {S.}~\bibnamefont {Chen}}, \bibinfo {author}
  {\bibfnamefont {X.}~\bibnamefont {Wen}}, \bibinfo {author} {\bibfnamefont
  {T.}~\bibnamefont {Li}},\ and\ \bibinfo {author} {\bibfnamefont
  {S.}~\bibnamefont {Zhang}},\ }\bibfield  {title} {\bibinfo {title}
  {High-order virtual gain for optical loss compensation in plasmonic
  metamaterials},\ }\href {https://doi.org/10.1038/s41567-026-03171-0}
  {\bibfield  {journal} {\bibinfo  {journal} {Nat. Phys.}\ }\textbf {\bibinfo
  {volume} {22}},\ \bibinfo {pages} {489} (\bibinfo {year} {2026})}\BibitemShut
  {NoStop}%
\bibitem [{\citenamefont {Kim}\ \emph {et~al.}(2022)\citenamefont {Kim},
  \citenamefont {Lepeshov}, \citenamefont {Krasnok},\ and\ \citenamefont
  {Al{\`u}}}]{Kim2022}%
  \BibitemOpen
  \bibfield  {author} {\bibinfo {author} {\bibfnamefont {S.}~\bibnamefont
  {Kim}}, \bibinfo {author} {\bibfnamefont {S.}~\bibnamefont {Lepeshov}},
  \bibinfo {author} {\bibfnamefont {A.}~\bibnamefont {Krasnok}},\ and\ \bibinfo
  {author} {\bibfnamefont {A.}~\bibnamefont {Al{\`u}}},\ }\bibfield  {title}
  {\bibinfo {title} {Beyond bounds on light scattering with complex frequency
  excitations},\ }\href {https://doi.org/10.1103/PhysRevLett.129.203601}
  {\bibfield  {journal} {\bibinfo  {journal} {Phys. Rev. Lett.}\ }\textbf
  {\bibinfo {volume} {129}},\ \bibinfo {pages} {203601} (\bibinfo {year}
  {2022})}\BibitemShut {NoStop}%
\bibitem [{\citenamefont {Li}\ \emph {et~al.}(2025)\citenamefont {Li},
  \citenamefont {Syuhri}, \citenamefont {Tarazaga},\ and\ \citenamefont
  {Pal}}]{Li2025}%
  \BibitemOpen
  \bibfield  {author} {\bibinfo {author} {\bibfnamefont {W.}~\bibnamefont
  {Li}}, \bibinfo {author} {\bibfnamefont {S.}~\bibnamefont {Syuhri}}, \bibinfo
  {author} {\bibfnamefont {P.}~\bibnamefont {Tarazaga}},\ and\ \bibinfo
  {author} {\bibfnamefont {R.~K.}\ \bibnamefont {Pal}},\ }\bibfield  {title}
  {\bibinfo {title} {Effective quality factor of mechanical resonators under
  complex-frequency excitations},\ }\href {https://doi.org/10.1103/vsph-wtk5}
  {\bibfield  {journal} {\bibinfo  {journal} {Phys. Rev. Appl.}\ }\textbf
  {\bibinfo {volume} {24}},\ \bibinfo {pages} {064034} (\bibinfo {year}
  {2025})}\BibitemShut {NoStop}%
\bibitem [{\citenamefont {Huang}\ \emph
  {et~al.}(2026{\natexlab{a}})\citenamefont {Huang}, \citenamefont {Hu},\ and\
  \citenamefont {Yang}}]{Huang2026}%
  \BibitemOpen
  \bibfield  {author} {\bibinfo {author} {\bibfnamefont {J.}~\bibnamefont
  {Huang}}, \bibinfo {author} {\bibfnamefont {J.}~\bibnamefont {Hu}},\ and\
  \bibinfo {author} {\bibfnamefont {Z.}~\bibnamefont {Yang}},\ }\bibfield
  {title} {\bibinfo {title} {Complex frequency detection in a subsystem},\
  }\href {https://doi.org/10.1038/s42005-026-02524-8} {\bibfield  {journal}
  {\bibinfo  {journal} {Commun. Phys.}\ }\textbf {\bibinfo {volume} {9}},\
  \bibinfo {pages} {84} (\bibinfo {year} {2026}{\natexlab{a}})}\BibitemShut
  {NoStop}%
\bibitem [{\citenamefont {Xue}\ \emph {et~al.}(2026)\citenamefont {Xue},
  \citenamefont {Zhang}, \citenamefont {Zhu}, \citenamefont {Sun},
  \citenamefont {Chen}, \citenamefont {Al{\`u}},\ and\ \citenamefont
  {Wan}}]{Xue2026}%
  \BibitemOpen
  \bibfield  {author} {\bibinfo {author} {\bibfnamefont {B.}~\bibnamefont
  {Xue}}, \bibinfo {author} {\bibfnamefont {R.}~\bibnamefont {Zhang}}, \bibinfo
  {author} {\bibfnamefont {Y.}~\bibnamefont {Zhu}}, \bibinfo {author}
  {\bibfnamefont {Y.}~\bibnamefont {Sun}}, \bibinfo {author} {\bibfnamefont
  {X.}~\bibnamefont {Chen}}, \bibinfo {author} {\bibfnamefont {A.}~\bibnamefont
  {Al{\`u}}},\ and\ \bibinfo {author} {\bibfnamefont {W.}~\bibnamefont {Wan}},\
  }\bibfield  {title} {\bibinfo {title} {Lasing-like dynamics with virtual gain
  driven by complex-frequency excitations},\ }\href
  {https://doi.org/10.1038/s41467-026-70123-w} {\bibfield  {journal} {\bibinfo
  {journal} {Nat. Commun.}\ }\textbf {\bibinfo {volume} {17}},\ \bibinfo
  {pages} {3359} (\bibinfo {year} {2026})}\BibitemShut {NoStop}%
\bibitem [{\citenamefont {Micklitz}\ \emph {et~al.}(2022)\citenamefont
  {Micklitz}, \citenamefont {Morningstar}, \citenamefont {Altland},\ and\
  \citenamefont {Huse}}]{Micklitz2022}%
  \BibitemOpen
  \bibfield  {author} {\bibinfo {author} {\bibfnamefont {T.}~\bibnamefont
  {Micklitz}}, \bibinfo {author} {\bibfnamefont {A.}~\bibnamefont
  {Morningstar}}, \bibinfo {author} {\bibfnamefont {A.}~\bibnamefont
  {Altland}},\ and\ \bibinfo {author} {\bibfnamefont {D.~A.}\ \bibnamefont
  {Huse}},\ }\bibfield  {title} {\bibinfo {title} {Emergence of {Fermi}'s
  {Golden} {Rule}},\ }\href {https://doi.org/10.1103/PhysRevLett.129.140402}
  {\bibfield  {journal} {\bibinfo  {journal} {Phys. Rev. Lett.}\ }\textbf
  {\bibinfo {volume} {129}},\ \bibinfo {pages} {140402} (\bibinfo {year}
  {2022})}\BibitemShut {NoStop}%
\bibitem [{NoteTDQ()}]{NoteTDQ}%
  \BibitemOpen
  \bibinfo {note} {In earlier real-time studies, a quasiparticle or a resonance
  that is fixed by the Hamiltonian builds up after a sudden
  excitation~\cite{Huber2001,Cetina2016,Gruson2016,Kaldun2016,Skou2021}, or is
  found from a finite system before waves return from its
  edges~\cite{Wang2026}. Here, the quasiparticles themselves change with the
  time of observation, and one set of them is replaced by another at a later
  time.}\BibitemShut {Stop}%
\bibitem [{\citenamefont {de~Vega}\ and\ \citenamefont
  {Alonso}(2017)}]{deVega2017}%
  \BibitemOpen
  \bibfield  {author} {\bibinfo {author} {\bibfnamefont {I.}~\bibnamefont
  {de~Vega}}\ and\ \bibinfo {author} {\bibfnamefont {D.}~\bibnamefont
  {Alonso}},\ }\bibfield  {title} {\bibinfo {title} {Dynamics of
  non-{Markovian} open quantum systems},\ }\href
  {https://doi.org/10.1103/RevModPhys.89.015001} {\bibfield  {journal}
  {\bibinfo  {journal} {Rev. Mod. Phys.}\ }\textbf {\bibinfo {volume} {89}},\
  \bibinfo {pages} {015001} (\bibinfo {year} {2017})}\BibitemShut {NoStop}%
\bibitem [{\citenamefont {Gonz{\'a}lez-Tudela}\ and\ \citenamefont
  {Cirac}(2017)}]{GonzalezTudela2017}%
  \BibitemOpen
  \bibfield  {author} {\bibinfo {author} {\bibfnamefont {A.}~\bibnamefont
  {Gonz{\'a}lez-Tudela}}\ and\ \bibinfo {author} {\bibfnamefont {J.~I.}\
  \bibnamefont {Cirac}},\ }\bibfield  {title} {\bibinfo {title} {{Markovian}
  and non-{Markovian} dynamics of quantum emitters coupled to two-dimensional
  structured reservoirs},\ }\href {https://doi.org/10.1103/PhysRevA.96.043811}
  {\bibfield  {journal} {\bibinfo  {journal} {Phys. Rev. A}\ }\textbf {\bibinfo
  {volume} {96}},\ \bibinfo {pages} {043811} (\bibinfo {year}
  {2017})}\BibitemShut {NoStop}%
\bibitem [{\citenamefont {Longhi}(2006)}]{Longhi2006}%
  \BibitemOpen
  \bibfield  {author} {\bibinfo {author} {\bibfnamefont {S.}~\bibnamefont
  {Longhi}},\ }\bibfield  {title} {\bibinfo {title} {Nonexponential decay via
  tunneling in tight-binding lattices and the optical {Zeno} effect},\ }\href
  {https://doi.org/10.1103/PhysRevLett.97.110402} {\bibfield  {journal}
  {\bibinfo  {journal} {Phys. Rev. Lett.}\ }\textbf {\bibinfo {volume} {97}},\
  \bibinfo {pages} {110402} (\bibinfo {year} {2006})}\BibitemShut {NoStop}%
\bibitem [{\citenamefont {Vicencio}\ \emph {et~al.}(2025)\citenamefont
  {Vicencio}, \citenamefont {C{\'a}rcamo-Macaya}, \citenamefont
  {Rom{\'a}n-Cort{\'e}s},\ and\ \citenamefont {Solano}}]{Vicencio2025}%
  \BibitemOpen
  \bibfield  {author} {\bibinfo {author} {\bibfnamefont {R.~A.}\ \bibnamefont
  {Vicencio}}, \bibinfo {author} {\bibfnamefont {F.~G.~L.}\ \bibnamefont
  {C{\'a}rcamo-Macaya}}, \bibinfo {author} {\bibfnamefont {E.}~\bibnamefont
  {Rom{\'a}n-Cort{\'e}s}},\ and\ \bibinfo {author} {\bibfnamefont
  {P.}~\bibnamefont {Solano}},\ }\bibfield  {title} {\bibinfo {title}
  {Observation of non-{Markovian} radiative phenomena in structured photonic
  lattices},\ }\href {https://doi.org/10.1103/b3kw-vv3s} {\bibfield  {journal}
  {\bibinfo  {journal} {Phys. Rev. Lett.}\ }\textbf {\bibinfo {volume} {135}},\
  \bibinfo {pages} {013601} (\bibinfo {year} {2025})}\BibitemShut {NoStop}%
\bibitem [{\citenamefont {Wei{\ss}e}\ \emph {et~al.}(2006)\citenamefont
  {Wei{\ss}e}, \citenamefont {Wellein}, \citenamefont {Alvermann},\ and\
  \citenamefont {Fehske}}]{Weisse2006}%
  \BibitemOpen
  \bibfield  {author} {\bibinfo {author} {\bibfnamefont {A.}~\bibnamefont
  {Wei{\ss}e}}, \bibinfo {author} {\bibfnamefont {G.}~\bibnamefont {Wellein}},
  \bibinfo {author} {\bibfnamefont {A.}~\bibnamefont {Alvermann}},\ and\
  \bibinfo {author} {\bibfnamefont {H.}~\bibnamefont {Fehske}},\ }\bibfield
  {title} {\bibinfo {title} {The kernel polynomial method},\ }\href
  {https://doi.org/10.1103/RevModPhys.78.275} {\bibfield  {journal} {\bibinfo
  {journal} {Rev. Mod. Phys.}\ }\textbf {\bibinfo {volume} {78}},\ \bibinfo
  {pages} {275} (\bibinfo {year} {2006})}\BibitemShut {NoStop}%
\bibitem [{NoteTR1()}]{NoteTR1}%
  \BibitemOpen
  \bibinfo {note} {The guide dispersion $E(k)=2t_1\cos k$ has maximum group
  velocity $2t_1$, so a wave emitted from the middle site $x_0=(L_x+1)/2$
  travels to the open ends of the guide and reflects back in time
  $t_{R1}=(L_x+1)/2t_1=24$, as for a defect side-coupled to a semi-infinite
  waveguide lattice~\cite{Longhi2026}.}\BibitemShut {Stop}%
\bibitem [{\citenamefont {Feshbach}(1958)}]{Feshbach1958}%
  \BibitemOpen
  \bibfield  {author} {\bibinfo {author} {\bibfnamefont {H.}~\bibnamefont
  {Feshbach}},\ }\bibfield  {title} {\bibinfo {title} {Unified theory of
  nuclear reactions},\ }\href {https://doi.org/10.1016/0003-4916(58)90007-1}
  {\bibfield  {journal} {\bibinfo  {journal} {Ann. Phys. (N.Y.)}\ }\textbf
  {\bibinfo {volume} {5}},\ \bibinfo {pages} {357} (\bibinfo {year}
  {1958})}\BibitemShut {NoStop}%
\bibitem [{\citenamefont {Feshbach}(1962)}]{Feshbach1962}%
  \BibitemOpen
  \bibfield  {author} {\bibinfo {author} {\bibfnamefont {H.}~\bibnamefont
  {Feshbach}},\ }\bibfield  {title} {\bibinfo {title} {A unified theory of
  nuclear reactions. {II}},\ }\href
  {https://doi.org/10.1016/0003-4916(62)90221-x} {\bibfield  {journal}
  {\bibinfo  {journal} {Ann. Phys. (N.Y.)}\ }\textbf {\bibinfo {volume} {19}},\
  \bibinfo {pages} {287} (\bibinfo {year} {1962})}\BibitemShut {NoStop}%
\bibitem [{\citenamefont {Rotter}(2009)}]{Rotter2009}%
  \BibitemOpen
  \bibfield  {author} {\bibinfo {author} {\bibfnamefont {I.}~\bibnamefont
  {Rotter}},\ }\bibfield  {title} {\bibinfo {title} {A non-{Hermitian}
  {Hamilton} operator and the physics of open quantum systems},\ }\href
  {https://doi.org/10.1088/1751-8113/42/15/153001} {\bibfield  {journal}
  {\bibinfo  {journal} {J. Phys. A: Math. Theor.}\ }\textbf {\bibinfo {volume}
  {42}},\ \bibinfo {pages} {153001} (\bibinfo {year} {2009})}\BibitemShut
  {NoStop}%
\bibitem [{\citenamefont {Ashida}\ \emph {et~al.}(2020)\citenamefont {Ashida},
  \citenamefont {Gong},\ and\ \citenamefont {Ueda}}]{Ashida2020}%
  \BibitemOpen
  \bibfield  {author} {\bibinfo {author} {\bibfnamefont {Y.}~\bibnamefont
  {Ashida}}, \bibinfo {author} {\bibfnamefont {Z.}~\bibnamefont {Gong}},\ and\
  \bibinfo {author} {\bibfnamefont {M.}~\bibnamefont {Ueda}},\ }\bibfield
  {title} {\bibinfo {title} {Non-{Hermitian} physics},\ }\href
  {https://doi.org/10.1080/00018732.2021.1876991} {\bibfield  {journal}
  {\bibinfo  {journal} {Adv. Phys.}\ }\textbf {\bibinfo {volume} {69}},\
  \bibinfo {pages} {249} (\bibinfo {year} {2020})}\BibitemShut {NoStop}%
\bibitem [{NoteSM()}]{NoteSM}%
  \BibitemOpen
  \bibinfo {note} {See Supplemental Material at [URL will be inserted by
  publisher] for the derivations of Eqs.~(4) and~(7), the steps and the source
  code behind each figure, the settings and results of the pole extraction, and
  tests of the numerical methods.}\BibitemShut {Stop}%
\bibitem [{\citenamefont {John}\ and\ \citenamefont {Wang}(1990)}]{John1990}%
  \BibitemOpen
  \bibfield  {author} {\bibinfo {author} {\bibfnamefont {S.}~\bibnamefont
  {John}}\ and\ \bibinfo {author} {\bibfnamefont {J.}~\bibnamefont {Wang}},\
  }\bibfield  {title} {\bibinfo {title} {Quantum electrodynamics near a
  photonic band gap: Photon bound states and dressed atoms},\ }\href
  {https://doi.org/10.1103/PhysRevLett.64.2418} {\bibfield  {journal} {\bibinfo
   {journal} {Phys. Rev. Lett.}\ }\textbf {\bibinfo {volume} {64}},\ \bibinfo
  {pages} {2418} (\bibinfo {year} {1990})}\BibitemShut {NoStop}%
\bibitem [{\citenamefont {Lombardo}\ \emph {et~al.}(2014)\citenamefont
  {Lombardo}, \citenamefont {Ciccarello},\ and\ \citenamefont
  {Palma}}]{Lombardo2014}%
  \BibitemOpen
  \bibfield  {author} {\bibinfo {author} {\bibfnamefont {F.}~\bibnamefont
  {Lombardo}}, \bibinfo {author} {\bibfnamefont {F.}~\bibnamefont
  {Ciccarello}},\ and\ \bibinfo {author} {\bibfnamefont {G.~M.}\ \bibnamefont
  {Palma}},\ }\bibfield  {title} {\bibinfo {title} {Photon localization versus
  population trapping in a coupled-cavity array},\ }\href
  {https://doi.org/10.1103/PhysRevA.89.053826} {\bibfield  {journal} {\bibinfo
  {journal} {Phys. Rev. A}\ }\textbf {\bibinfo {volume} {89}},\ \bibinfo
  {pages} {053826} (\bibinfo {year} {2014})}\BibitemShut {NoStop}%
\bibitem [{\citenamefont {Calaj{\'o}}\ \emph {et~al.}(2016)\citenamefont
  {Calaj{\'o}}, \citenamefont {Ciccarello}, \citenamefont {Chang},\ and\
  \citenamefont {Rabl}}]{Calajo2016}%
  \BibitemOpen
  \bibfield  {author} {\bibinfo {author} {\bibfnamefont {G.}~\bibnamefont
  {Calaj{\'o}}}, \bibinfo {author} {\bibfnamefont {F.}~\bibnamefont
  {Ciccarello}}, \bibinfo {author} {\bibfnamefont {D.}~\bibnamefont {Chang}},\
  and\ \bibinfo {author} {\bibfnamefont {P.}~\bibnamefont {Rabl}},\ }\bibfield
  {title} {\bibinfo {title} {Atom-field dressed states in slow-light waveguide
  {QED}},\ }\href {https://doi.org/10.1103/PhysRevA.93.033833} {\bibfield
  {journal} {\bibinfo  {journal} {Phys. Rev. A}\ }\textbf {\bibinfo {volume}
  {93}},\ \bibinfo {pages} {033833} (\bibinfo {year} {2016})}\BibitemShut
  {NoStop}%
\bibitem [{\citenamefont {Huang}\ \emph
  {et~al.}(2026{\natexlab{b}})\citenamefont {Huang}, \citenamefont {Ding},
  \citenamefont {Hu},\ and\ \citenamefont {Yang}}]{Huang2026CFF}%
  \BibitemOpen
  \bibfield  {author} {\bibinfo {author} {\bibfnamefont {J.}~\bibnamefont
  {Huang}}, \bibinfo {author} {\bibfnamefont {K.}~\bibnamefont {Ding}},
  \bibinfo {author} {\bibfnamefont {J.}~\bibnamefont {Hu}},\ and\ \bibinfo
  {author} {\bibfnamefont {Z.}~\bibnamefont {Yang}},\ }\bibfield  {title}
  {\bibinfo {title} {Complex frequency fingerprint: Experimentally accessible
  method for detecting complex-valued eigenfrequencies},\ }\href
  {https://doi.org/10.1103/x7jh-8k3p} {\bibfield  {journal} {\bibinfo
  {journal} {Phys. Rev. B}\ }\textbf {\bibinfo {volume} {113}},\ \bibinfo
  {pages} {075128} (\bibinfo {year} {2026}{\natexlab{b}})}\BibitemShut
  {NoStop}%
\bibitem [{\citenamefont {Ching}\ \emph {et~al.}(1998)\citenamefont {Ching},
  \citenamefont {Leung}, \citenamefont {{Maassen van den Brink}}, \citenamefont
  {Suen}, \citenamefont {Tong},\ and\ \citenamefont {Young}}]{Ching1998}%
  \BibitemOpen
  \bibfield  {author} {\bibinfo {author} {\bibfnamefont {E.~S.~C.}\
  \bibnamefont {Ching}}, \bibinfo {author} {\bibfnamefont {P.~T.}\ \bibnamefont
  {Leung}}, \bibinfo {author} {\bibfnamefont {A.}~\bibnamefont {{Maassen van
  den Brink}}}, \bibinfo {author} {\bibfnamefont {W.~M.}\ \bibnamefont {Suen}},
  \bibinfo {author} {\bibfnamefont {S.~S.}\ \bibnamefont {Tong}},\ and\
  \bibinfo {author} {\bibfnamefont {K.}~\bibnamefont {Young}},\ }\bibfield
  {title} {\bibinfo {title} {Quasinormal-mode expansion for waves in open
  systems},\ }\href {https://doi.org/10.1103/RevModPhys.70.1545} {\bibfield
  {journal} {\bibinfo  {journal} {Rev. Mod. Phys.}\ }\textbf {\bibinfo {volume}
  {70}},\ \bibinfo {pages} {1545} (\bibinfo {year} {1998})}\BibitemShut
  {NoStop}%
\bibitem [{\citenamefont {Lalanne}\ \emph {et~al.}(2018)\citenamefont
  {Lalanne}, \citenamefont {Yan}, \citenamefont {Vynck}, \citenamefont
  {Sauvan},\ and\ \citenamefont {Hugonin}}]{Lalanne2018}%
  \BibitemOpen
  \bibfield  {author} {\bibinfo {author} {\bibfnamefont {P.}~\bibnamefont
  {Lalanne}}, \bibinfo {author} {\bibfnamefont {W.}~\bibnamefont {Yan}},
  \bibinfo {author} {\bibfnamefont {K.}~\bibnamefont {Vynck}}, \bibinfo
  {author} {\bibfnamefont {C.}~\bibnamefont {Sauvan}},\ and\ \bibinfo {author}
  {\bibfnamefont {J.-P.}\ \bibnamefont {Hugonin}},\ }\bibfield  {title}
  {\bibinfo {title} {Light interaction with photonic and plasmonic
  resonances},\ }\href {https://doi.org/10.1002/lpor.201700113} {\bibfield
  {journal} {\bibinfo  {journal} {Laser Photonics Rev.}\ }\textbf {\bibinfo
  {volume} {12}},\ \bibinfo {pages} {1700113} (\bibinfo {year}
  {2018})}\BibitemShut {NoStop}%
\bibitem [{NoteSteps()}]{NoteSteps}%
  \BibitemOpen
  \bibinfo {note} {After the first return, the steps bring no lasting new peaks
  near $\omega=0$ [Fig.~\ref{fig:plateaus}(b)]: the response is relaxing toward
  plateau II, and it does so in steps because each reflection from the ends of
  the guide returns one more echo to the
  impurity~\cite{Stey1972,Milonni1983,Giessen1996,Ferreira2021,Sergeev2026}.}\BibitemShut
  {Stop}%
\bibitem [{\citenamefont {Tufarelli}\ \emph {et~al.}(2014)\citenamefont
  {Tufarelli}, \citenamefont {Kim},\ and\ \citenamefont
  {Ciccarello}}]{Tufarelli2014}%
  \BibitemOpen
  \bibfield  {author} {\bibinfo {author} {\bibfnamefont {T.}~\bibnamefont
  {Tufarelli}}, \bibinfo {author} {\bibfnamefont {M.~S.}\ \bibnamefont {Kim}},\
  and\ \bibinfo {author} {\bibfnamefont {F.}~\bibnamefont {Ciccarello}},\
  }\bibfield  {title} {\bibinfo {title} {Non-{Markovianity} of a quantum
  emitter in front of a mirror},\ }\href
  {https://doi.org/10.1103/PhysRevA.90.012113} {\bibfield  {journal} {\bibinfo
  {journal} {Phys. Rev. A}\ }\textbf {\bibinfo {volume} {90}},\ \bibinfo
  {pages} {012113} (\bibinfo {year} {2014})}\BibitemShut {NoStop}%
\bibitem [{\citenamefont {Krimer}\ \emph {et~al.}(2014)\citenamefont {Krimer},
  \citenamefont {Liertzer}, \citenamefont {Rotter},\ and\ \citenamefont
  {T{\"u}reci}}]{Krimer2014}%
  \BibitemOpen
  \bibfield  {author} {\bibinfo {author} {\bibfnamefont {D.~O.}\ \bibnamefont
  {Krimer}}, \bibinfo {author} {\bibfnamefont {M.}~\bibnamefont {Liertzer}},
  \bibinfo {author} {\bibfnamefont {S.}~\bibnamefont {Rotter}},\ and\ \bibinfo
  {author} {\bibfnamefont {H.~E.}\ \bibnamefont {T{\"u}reci}},\ }\bibfield
  {title} {\bibinfo {title} {Route from spontaneous decay to complex multimode
  dynamics in cavity {QED}},\ }\href
  {https://doi.org/10.1103/PhysRevA.89.033820} {\bibfield  {journal} {\bibinfo
  {journal} {Phys. Rev. A}\ }\textbf {\bibinfo {volume} {89}},\ \bibinfo
  {pages} {033820} (\bibinfo {year} {2014})}\BibitemShut {NoStop}%
\bibitem [{\citenamefont {Bixon}\ and\ \citenamefont
  {Jortner}(1968)}]{BixonJortner1968}%
  \BibitemOpen
  \bibfield  {author} {\bibinfo {author} {\bibfnamefont {M.}~\bibnamefont
  {Bixon}}\ and\ \bibinfo {author} {\bibfnamefont {J.}~\bibnamefont
  {Jortner}},\ }\bibfield  {title} {\bibinfo {title} {Intramolecular
  radiationless transitions},\ }\href {https://doi.org/10.1063/1.1668703}
  {\bibfield  {journal} {\bibinfo  {journal} {J. Chem. Phys.}\ }\textbf
  {\bibinfo {volume} {48}},\ \bibinfo {pages} {715} (\bibinfo {year}
  {1968})}\BibitemShut {NoStop}%
\bibitem [{\citenamefont {Ho}\ and\ \citenamefont
  {Kalman}(1966)}]{HoKalman1966}%
  \BibitemOpen
  \bibfield  {author} {\bibinfo {author} {\bibfnamefont {B.~L.}\ \bibnamefont
  {Ho}}\ and\ \bibinfo {author} {\bibfnamefont {R.~E.}\ \bibnamefont
  {Kalman}},\ }\bibfield  {title} {\bibinfo {title} {Effective construction of
  linear state-variable models from input/output functions},\ }\href
  {https://doi.org/10.1524/auto.1966.14.112.545} {\bibfield  {journal}
  {\bibinfo  {journal} {Regelungstechnik}\ }\textbf {\bibinfo {volume} {14}},\
  \bibinfo {pages} {545} (\bibinfo {year} {1966})}\BibitemShut {NoStop}%
\bibitem [{\citenamefont {Kung}\ \emph {et~al.}(1983)\citenamefont {Kung},
  \citenamefont {Arun},\ and\ \citenamefont {Bhaskar~Rao}}]{Kung1983}%
  \BibitemOpen
  \bibfield  {author} {\bibinfo {author} {\bibfnamefont {S.~Y.}\ \bibnamefont
  {Kung}}, \bibinfo {author} {\bibfnamefont {K.~S.}\ \bibnamefont {Arun}},\
  and\ \bibinfo {author} {\bibfnamefont {D.~V.}\ \bibnamefont {Bhaskar~Rao}},\
  }\bibfield  {title} {\bibinfo {title} {State-space and singular-value
  decomposition-based approximation methods for the harmonic retrieval
  problem},\ }\href {https://doi.org/10.1364/JOSA.73.001799} {\bibfield
  {journal} {\bibinfo  {journal} {J. Opt. Soc. Am.}\ }\textbf {\bibinfo
  {volume} {73}},\ \bibinfo {pages} {1799} (\bibinfo {year}
  {1983})}\BibitemShut {NoStop}%
\bibitem [{\citenamefont {Roy}\ and\ \citenamefont
  {Kailath}(1989)}]{RoyKailath1989}%
  \BibitemOpen
  \bibfield  {author} {\bibinfo {author} {\bibfnamefont {R.}~\bibnamefont
  {Roy}}\ and\ \bibinfo {author} {\bibfnamefont {T.}~\bibnamefont {Kailath}},\
  }\bibfield  {title} {\bibinfo {title} {{ESPRIT}---estimation of signal
  parameters via rotational invariance techniques},\ }\href
  {https://doi.org/10.1109/29.32276} {\bibfield  {journal} {\bibinfo  {journal}
  {IEEE Trans. Acoust. Speech Signal Process.}\ }\textbf {\bibinfo {volume}
  {37}},\ \bibinfo {pages} {984} (\bibinfo {year} {1989})}\BibitemShut
  {NoStop}%
\bibitem [{\citenamefont {Hua}\ and\ \citenamefont
  {Sarkar}(1990)}]{HuaSarkar1990}%
  \BibitemOpen
  \bibfield  {author} {\bibinfo {author} {\bibfnamefont {Y.}~\bibnamefont
  {Hua}}\ and\ \bibinfo {author} {\bibfnamefont {T.~K.}\ \bibnamefont
  {Sarkar}},\ }\bibfield  {title} {\bibinfo {title} {Matrix pencil method for
  estimating parameters of exponentially damped/undamped sinusoids in noise},\
  }\href {https://doi.org/10.1109/29.56027} {\bibfield  {journal} {\bibinfo
  {journal} {IEEE Trans. Acoust. Speech Signal Process.}\ }\textbf {\bibinfo
  {volume} {38}},\ \bibinfo {pages} {814} (\bibinfo {year} {1990})}\BibitemShut
  {NoStop}%
\bibitem [{\citenamefont {Mandelshtam}\ and\ \citenamefont
  {Taylor}(1997)}]{Mandelshtam1997}%
  \BibitemOpen
  \bibfield  {author} {\bibinfo {author} {\bibfnamefont {V.~A.}\ \bibnamefont
  {Mandelshtam}}\ and\ \bibinfo {author} {\bibfnamefont {H.~S.}\ \bibnamefont
  {Taylor}},\ }\bibfield  {title} {\bibinfo {title} {Harmonic inversion of time
  signals and its applications},\ }\href {https://doi.org/10.1063/1.475324}
  {\bibfield  {journal} {\bibinfo  {journal} {J. Chem. Phys.}\ }\textbf
  {\bibinfo {volume} {107}},\ \bibinfo {pages} {6756} (\bibinfo {year}
  {1997})}\BibitemShut {NoStop}%
\bibitem [{\citenamefont {Ba{\~n}uls}\ \emph {et~al.}(2020)\citenamefont
  {Ba{\~n}uls}, \citenamefont {Heller}, \citenamefont {Jansen}, \citenamefont
  {Knaute},\ and\ \citenamefont {Svensson}}]{Banuls2020}%
  \BibitemOpen
  \bibfield  {author} {\bibinfo {author} {\bibfnamefont {M.~C.}\ \bibnamefont
  {Ba{\~n}uls}}, \bibinfo {author} {\bibfnamefont {M.~P.}\ \bibnamefont
  {Heller}}, \bibinfo {author} {\bibfnamefont {K.}~\bibnamefont {Jansen}},
  \bibinfo {author} {\bibfnamefont {J.}~\bibnamefont {Knaute}},\ and\ \bibinfo
  {author} {\bibfnamefont {V.}~\bibnamefont {Svensson}},\ }\bibfield  {title}
  {\bibinfo {title} {From spin chains to real-time thermal field theory using
  tensor networks},\ }\href {https://doi.org/10.1103/PhysRevResearch.2.033301}
  {\bibfield  {journal} {\bibinfo  {journal} {Phys. Rev. Res.}\ }\textbf
  {\bibinfo {volume} {2}},\ \bibinfo {pages} {033301} (\bibinfo {year}
  {2020})}\BibitemShut {NoStop}%
\bibitem [{\citenamefont {Erpenbeck}\ \emph {et~al.}(2026)\citenamefont
  {Erpenbeck}, \citenamefont {Zhu}, \citenamefont {Yu}, \citenamefont {Zhang},
  \citenamefont {Gerum}, \citenamefont {Goulko}, \citenamefont {Yang},
  \citenamefont {Cohen},\ and\ \citenamefont {Gull}}]{Erpenbeck2026}%
  \BibitemOpen
  \bibfield  {author} {\bibinfo {author} {\bibfnamefont {A.}~\bibnamefont
  {Erpenbeck}}, \bibinfo {author} {\bibfnamefont {Y.}~\bibnamefont {Zhu}},
  \bibinfo {author} {\bibfnamefont {Y.}~\bibnamefont {Yu}}, \bibinfo {author}
  {\bibfnamefont {L.}~\bibnamefont {Zhang}}, \bibinfo {author} {\bibfnamefont
  {R.}~\bibnamefont {Gerum}}, \bibinfo {author} {\bibfnamefont
  {O.}~\bibnamefont {Goulko}}, \bibinfo {author} {\bibfnamefont
  {C.}~\bibnamefont {Yang}}, \bibinfo {author} {\bibfnamefont {G.}~\bibnamefont
  {Cohen}},\ and\ \bibinfo {author} {\bibfnamefont {E.}~\bibnamefont {Gull}},\
  }\bibfield  {title} {\bibinfo {title} {Compact representation and long-time
  extrapolation of real-time data for quantum systems using the {ESPRIT}
  algorithm},\ }\href {https://doi.org/10.1103/8vzv-y74m} {\bibfield  {journal}
  {\bibinfo  {journal} {Phys. Rev. B}\ }\textbf {\bibinfo {volume} {113}},\
  \bibinfo {pages} {115129} (\bibinfo {year} {2026})}\BibitemShut {NoStop}%
\bibitem [{NoteSampling()}]{NoteSampling}%
  \BibitemOpen
  \bibinfo {note} {The sampling step is $h=0.2$ for the impurity model and
  $h=0.125$ for the spin chain. For the spin chain, we impose
  $\mathrm{Im}\,z_l\le0$ by a bounded least-squares fit wherever a pole would
  grow, and an accuracy of $5\%$ means that the largest deviation from the
  exact response, over $0\le\omega\le2$ and all times up to $t$, is below $5\%$
  of its largest value there. In Fig.~\ref{fig:chain}(g), one pair of poles
  lies on this bound, $\mathrm{Im}\,z_l=0$; together with the other poles above
  the drive, $\mathrm{Im}\,z_l>-\gamma$, it makes the response grow at late
  times.}\BibitemShut {Stop}%
\bibitem [{NoteM71()}]{NoteM71}%
  \BibitemOpen
  \bibinfo {note} {Here $m=73$ is the number of poles of $G_{\mathrm{II}}$. The
  record itself suggests $m=71$: the singular values of its Hankel matrix drop
  by a factor of $17$ after the $71$st, and $m=71$ reproduces the $13$ poles of
  Fig.~\ref{fig:plateaus}(c) within $10^{-8}$. The two additional poles at
  $m=73$ have weight below $10^{-8}$ and correspond to no pole of
  $G_{\mathrm{II}}$.}\BibitemShut {Stop}%
\bibitem [{\citenamefont {Herbrych}\ \emph {et~al.}(2012)\citenamefont
  {Herbrych}, \citenamefont {Steinigeweg},\ and\ \citenamefont
  {Prelov{\v{s}}ek}}]{Herbrych2012}%
  \BibitemOpen
  \bibfield  {author} {\bibinfo {author} {\bibfnamefont {J.}~\bibnamefont
  {Herbrych}}, \bibinfo {author} {\bibfnamefont {R.}~\bibnamefont
  {Steinigeweg}},\ and\ \bibinfo {author} {\bibfnamefont {P.}~\bibnamefont
  {Prelov{\v{s}}ek}},\ }\bibfield  {title} {\bibinfo {title} {Spin
  hydrodynamics in the {$S=1/2$} anisotropic {Heisenberg} chain},\ }\href
  {https://doi.org/10.1103/PhysRevB.86.115106} {\bibfield  {journal} {\bibinfo
  {journal} {Phys. Rev. B}\ }\textbf {\bibinfo {volume} {86}},\ \bibinfo
  {pages} {115106} (\bibinfo {year} {2012})}\BibitemShut {NoStop}%
\bibitem [{\citenamefont {Bertini}\ \emph {et~al.}(2021)\citenamefont
  {Bertini}, \citenamefont {Heidrich-Meisner}, \citenamefont {Karrasch},
  \citenamefont {Prosen}, \citenamefont {Steinigeweg},\ and\ \citenamefont
  {{\v{Z}}nidari{\v{c}}}}]{Bertini2021}%
  \BibitemOpen
  \bibfield  {author} {\bibinfo {author} {\bibfnamefont {B.}~\bibnamefont
  {Bertini}}, \bibinfo {author} {\bibfnamefont {F.}~\bibnamefont
  {Heidrich-Meisner}}, \bibinfo {author} {\bibfnamefont {C.}~\bibnamefont
  {Karrasch}}, \bibinfo {author} {\bibfnamefont {T.}~\bibnamefont {Prosen}},
  \bibinfo {author} {\bibfnamefont {R.}~\bibnamefont {Steinigeweg}},\ and\
  \bibinfo {author} {\bibfnamefont {M.}~\bibnamefont {{\v{Z}}nidari{\v{c}}}},\
  }\bibfield  {title} {\bibinfo {title} {Finite-temperature transport in
  one-dimensional quantum lattice models},\ }\href
  {https://doi.org/10.1103/RevModPhys.93.025003} {\bibfield  {journal}
  {\bibinfo  {journal} {Rev. Mod. Phys.}\ }\textbf {\bibinfo {volume} {93}},\
  \bibinfo {pages} {025003} (\bibinfo {year} {2021})}\BibitemShut {NoStop}%
\bibitem [{\citenamefont {Yang}\ \emph {et~al.}(2025)\citenamefont {Yang},
  \citenamefont {Wang}, \citenamefont {Huang}, \citenamefont {Zheng},\ and\
  \citenamefont {Hu}}]{Yang2025CFF}%
  \BibitemOpen
  \bibfield  {author} {\bibinfo {author} {\bibfnamefont {Z.}~\bibnamefont
  {Yang}}, \bibinfo {author} {\bibfnamefont {Z.}~\bibnamefont {Wang}}, \bibinfo
  {author} {\bibfnamefont {J.}~\bibnamefont {Huang}}, \bibinfo {author}
  {\bibfnamefont {Z.}~\bibnamefont {Zheng}},\ and\ \bibinfo {author}
  {\bibfnamefont {J.}~\bibnamefont {Hu}},\ }\href@noop {} {\bibinfo {title}
  {Complex frequency fingerprint: Interacting driven non-{Hermitian} skin
  effect}} (\bibinfo {year} {2025}),\ \Eprint
  {https://arxiv.org/abs/2509.18828} {arXiv:2509.18828 [cond-mat.mes-hall]}
  \BibitemShut {NoStop}%
\bibitem [{\citenamefont {Prosen}(2002)}]{Prosen2002}%
  \BibitemOpen
  \bibfield  {author} {\bibinfo {author} {\bibfnamefont {T.}~\bibnamefont
  {Prosen}},\ }\bibfield  {title} {\bibinfo {title} {{Ruelle} resonances in
  quantum many-body dynamics},\ }\href
  {https://doi.org/10.1088/0305-4470/35/48/102} {\bibfield  {journal} {\bibinfo
   {journal} {J. Phys. A: Math. Gen.}\ }\textbf {\bibinfo {volume} {35}},\
  \bibinfo {pages} {L737} (\bibinfo {year} {2002})}\BibitemShut {NoStop}%
\bibitem [{\citenamefont {Mori}(2024)}]{Mori2024}%
  \BibitemOpen
  \bibfield  {author} {\bibinfo {author} {\bibfnamefont {T.}~\bibnamefont
  {Mori}},\ }\bibfield  {title} {\bibinfo {title} {{Liouvillian}-gap analysis
  of open quantum many-body systems in the weak dissipation limit},\ }\href
  {https://doi.org/10.1103/PhysRevB.109.064311} {\bibfield  {journal} {\bibinfo
   {journal} {Phys. Rev. B}\ }\textbf {\bibinfo {volume} {109}},\ \bibinfo
  {pages} {064311} (\bibinfo {year} {2024})}\BibitemShut {NoStop}%
\bibitem [{\citenamefont {{\v{Z}}nidari{\v{c}}}(2024)}]{Znidaric2024}%
  \BibitemOpen
  \bibfield  {author} {\bibinfo {author} {\bibfnamefont {M.}~\bibnamefont
  {{\v{Z}}nidari{\v{c}}}},\ }\bibfield  {title} {\bibinfo {title}
  {Momentum-dependent quantum {Ruelle-Pollicott} resonances in translationally
  invariant many-body systems},\ }\href
  {https://doi.org/10.1103/PhysRevE.110.054204} {\bibfield  {journal} {\bibinfo
   {journal} {Phys. Rev. E}\ }\textbf {\bibinfo {volume} {110}},\ \bibinfo
  {pages} {054204} (\bibinfo {year} {2024})}\BibitemShut {NoStop}%
\bibitem [{\citenamefont {Jacoby}\ \emph {et~al.}(2025)\citenamefont {Jacoby},
  \citenamefont {Huse},\ and\ \citenamefont {Gopalakrishnan}}]{Jacoby2025}%
  \BibitemOpen
  \bibfield  {author} {\bibinfo {author} {\bibfnamefont {J.~A.}\ \bibnamefont
  {Jacoby}}, \bibinfo {author} {\bibfnamefont {D.~A.}\ \bibnamefont {Huse}},\
  and\ \bibinfo {author} {\bibfnamefont {S.}~\bibnamefont {Gopalakrishnan}},\
  }\bibfield  {title} {\bibinfo {title} {Spectral gaps of local quantum
  channels in the weak-dissipation limit},\ }\href
  {https://doi.org/10.1103/PhysRevB.111.104303} {\bibfield  {journal} {\bibinfo
   {journal} {Phys. Rev. B}\ }\textbf {\bibinfo {volume} {111}},\ \bibinfo
  {pages} {104303} (\bibinfo {year} {2025})}\BibitemShut {NoStop}%
\bibitem [{\citenamefont {Duh}\ and\ \citenamefont
  {{\v{Z}}nidari{\v{c}}}(2026)}]{Duh2026}%
  \BibitemOpen
  \bibfield  {author} {\bibinfo {author} {\bibfnamefont {U.}~\bibnamefont
  {Duh}}\ and\ \bibinfo {author} {\bibfnamefont {M.}~\bibnamefont
  {{\v{Z}}nidari{\v{c}}}},\ }\bibfield  {title} {\bibinfo {title}
  {{Ruelle-Pollicott} resonances of diffusive {U(1)}-invariant qubit
  circuits},\ }\href {https://doi.org/10.21468/SciPostPhys.20.2.061} {\bibfield
   {journal} {\bibinfo  {journal} {SciPost Phys.}\ }\textbf {\bibinfo {volume}
  {20}},\ \bibinfo {pages} {061} (\bibinfo {year} {2026})}\BibitemShut
  {NoStop}%
\bibitem [{\citenamefont {White}\ and\ \citenamefont
  {Affleck}(2008)}]{White2008}%
  \BibitemOpen
  \bibfield  {author} {\bibinfo {author} {\bibfnamefont {S.~R.}\ \bibnamefont
  {White}}\ and\ \bibinfo {author} {\bibfnamefont {I.}~\bibnamefont
  {Affleck}},\ }\bibfield  {title} {\bibinfo {title} {Spectral function for the
  {$S=1$} {Heisenberg} antiferromagnetic chain},\ }\href
  {https://doi.org/10.1103/PhysRevB.77.134437} {\bibfield  {journal} {\bibinfo
  {journal} {Phys. Rev. B}\ }\textbf {\bibinfo {volume} {77}},\ \bibinfo
  {pages} {134437} (\bibinfo {year} {2008})}\BibitemShut {NoStop}%
\bibitem [{\citenamefont {Barthel}\ \emph {et~al.}(2009)\citenamefont
  {Barthel}, \citenamefont {Schollw{\"o}ck},\ and\ \citenamefont
  {White}}]{Barthel2009}%
  \BibitemOpen
  \bibfield  {author} {\bibinfo {author} {\bibfnamefont {T.}~\bibnamefont
  {Barthel}}, \bibinfo {author} {\bibfnamefont {U.}~\bibnamefont
  {Schollw{\"o}ck}},\ and\ \bibinfo {author} {\bibfnamefont {S.~R.}\
  \bibnamefont {White}},\ }\bibfield  {title} {\bibinfo {title} {Spectral
  functions in one-dimensional quantum systems at finite temperature using the
  density matrix renormalization group},\ }\href
  {https://doi.org/10.1103/PhysRevB.79.245101} {\bibfield  {journal} {\bibinfo
  {journal} {Phys. Rev. B}\ }\textbf {\bibinfo {volume} {79}},\ \bibinfo
  {pages} {245101} (\bibinfo {year} {2009})}\BibitemShut {NoStop}%
\bibitem [{\citenamefont {Georges}\ \emph {et~al.}(1996)\citenamefont
  {Georges}, \citenamefont {Kotliar}, \citenamefont {Krauth},\ and\
  \citenamefont {Rozenberg}}]{Georges1996}%
  \BibitemOpen
  \bibfield  {author} {\bibinfo {author} {\bibfnamefont {A.}~\bibnamefont
  {Georges}}, \bibinfo {author} {\bibfnamefont {G.}~\bibnamefont {Kotliar}},
  \bibinfo {author} {\bibfnamefont {W.}~\bibnamefont {Krauth}},\ and\ \bibinfo
  {author} {\bibfnamefont {M.~J.}\ \bibnamefont {Rozenberg}},\ }\bibfield
  {title} {\bibinfo {title} {Dynamical mean-field theory of strongly correlated
  fermion systems and the limit of infinite dimensions},\ }\href
  {https://doi.org/10.1103/RevModPhys.68.13} {\bibfield  {journal} {\bibinfo
  {journal} {Rev. Mod. Phys.}\ }\textbf {\bibinfo {volume} {68}},\ \bibinfo
  {pages} {13} (\bibinfo {year} {1996})}\BibitemShut {NoStop}%
\bibitem [{\citenamefont {Aoki}\ \emph {et~al.}(2014)\citenamefont {Aoki},
  \citenamefont {Tsuji}, \citenamefont {Eckstein}, \citenamefont {Kollar},
  \citenamefont {Oka},\ and\ \citenamefont {Werner}}]{Aoki2014}%
  \BibitemOpen
  \bibfield  {author} {\bibinfo {author} {\bibfnamefont {H.}~\bibnamefont
  {Aoki}}, \bibinfo {author} {\bibfnamefont {N.}~\bibnamefont {Tsuji}},
  \bibinfo {author} {\bibfnamefont {M.}~\bibnamefont {Eckstein}}, \bibinfo
  {author} {\bibfnamefont {M.}~\bibnamefont {Kollar}}, \bibinfo {author}
  {\bibfnamefont {T.}~\bibnamefont {Oka}},\ and\ \bibinfo {author}
  {\bibfnamefont {P.}~\bibnamefont {Werner}},\ }\bibfield  {title} {\bibinfo
  {title} {Nonequilibrium dynamical mean-field theory and its applications},\
  }\href {https://doi.org/10.1103/RevModPhys.86.779} {\bibfield  {journal}
  {\bibinfo  {journal} {Rev. Mod. Phys.}\ }\textbf {\bibinfo {volume} {86}},\
  \bibinfo {pages} {779} (\bibinfo {year} {2014})}\BibitemShut {NoStop}%
\bibitem [{\citenamefont {Huber}\ \emph {et~al.}(2001)\citenamefont {Huber},
  \citenamefont {Tauser}, \citenamefont {Brodschelm}, \citenamefont {Bichler},
  \citenamefont {Abstreiter},\ and\ \citenamefont {Leitenstorfer}}]{Huber2001}%
  \BibitemOpen
  \bibfield  {author} {\bibinfo {author} {\bibfnamefont {R.}~\bibnamefont
  {Huber}}, \bibinfo {author} {\bibfnamefont {F.}~\bibnamefont {Tauser}},
  \bibinfo {author} {\bibfnamefont {A.}~\bibnamefont {Brodschelm}}, \bibinfo
  {author} {\bibfnamefont {M.}~\bibnamefont {Bichler}}, \bibinfo {author}
  {\bibfnamefont {G.}~\bibnamefont {Abstreiter}},\ and\ \bibinfo {author}
  {\bibfnamefont {A.}~\bibnamefont {Leitenstorfer}},\ }\bibfield  {title}
  {\bibinfo {title} {How many-particle interactions develop after ultrafast
  excitation of an electron--hole plasma},\ }\href
  {https://doi.org/10.1038/35104522} {\bibfield  {journal} {\bibinfo  {journal}
  {Nature (London)}\ }\textbf {\bibinfo {volume} {414}},\ \bibinfo {pages}
  {286} (\bibinfo {year} {2001})}\BibitemShut {NoStop}%
\bibitem [{\citenamefont {Cetina}\ \emph {et~al.}(2016)\citenamefont {Cetina},
  \citenamefont {Jag}, \citenamefont {Lous}, \citenamefont {Fritsche},
  \citenamefont {Walraven}, \citenamefont {Grimm}, \citenamefont {Levinsen},
  \citenamefont {Parish}, \citenamefont {Schmidt}, \citenamefont {Knap},\ and\
  \citenamefont {Demler}}]{Cetina2016}%
  \BibitemOpen
  \bibfield  {author} {\bibinfo {author} {\bibfnamefont {M.}~\bibnamefont
  {Cetina}}, \bibinfo {author} {\bibfnamefont {M.}~\bibnamefont {Jag}},
  \bibinfo {author} {\bibfnamefont {R.~S.}\ \bibnamefont {Lous}}, \bibinfo
  {author} {\bibfnamefont {I.}~\bibnamefont {Fritsche}}, \bibinfo {author}
  {\bibfnamefont {J.~T.~M.}\ \bibnamefont {Walraven}}, \bibinfo {author}
  {\bibfnamefont {R.}~\bibnamefont {Grimm}}, \bibinfo {author} {\bibfnamefont
  {J.}~\bibnamefont {Levinsen}}, \bibinfo {author} {\bibfnamefont {M.~M.}\
  \bibnamefont {Parish}}, \bibinfo {author} {\bibfnamefont {R.}~\bibnamefont
  {Schmidt}}, \bibinfo {author} {\bibfnamefont {M.}~\bibnamefont {Knap}},\ and\
  \bibinfo {author} {\bibfnamefont {E.}~\bibnamefont {Demler}},\ }\bibfield
  {title} {\bibinfo {title} {Ultrafast many-body interferometry of impurities
  coupled to a {Fermi} sea},\ }\href {https://doi.org/10.1126/science.aaf5134}
  {\bibfield  {journal} {\bibinfo  {journal} {Science}\ }\textbf {\bibinfo
  {volume} {354}},\ \bibinfo {pages} {96} (\bibinfo {year} {2016})}\BibitemShut
  {NoStop}%
\bibitem [{\citenamefont {Gruson}\ \emph {et~al.}(2016)\citenamefont {Gruson},
  \citenamefont {Barreau}, \citenamefont {Jim{\'e}nez-Gal{\'a}n}, \citenamefont
  {Risoud}, \citenamefont {Caillat}, \citenamefont {Maquet}, \citenamefont
  {Carr{\'e}}, \citenamefont {Lepetit}, \citenamefont {Hergott}, \citenamefont
  {Ruchon}, \citenamefont {Argenti}, \citenamefont {Ta{\"i}eb}, \citenamefont
  {Mart{\'i}n},\ and\ \citenamefont {Sali{\`e}res}}]{Gruson2016}%
  \BibitemOpen
  \bibfield  {author} {\bibinfo {author} {\bibfnamefont {V.}~\bibnamefont
  {Gruson}}, \bibinfo {author} {\bibfnamefont {L.}~\bibnamefont {Barreau}},
  \bibinfo {author} {\bibfnamefont {{\'A}.}~\bibnamefont
  {Jim{\'e}nez-Gal{\'a}n}}, \bibinfo {author} {\bibfnamefont {F.}~\bibnamefont
  {Risoud}}, \bibinfo {author} {\bibfnamefont {J.}~\bibnamefont {Caillat}},
  \bibinfo {author} {\bibfnamefont {A.}~\bibnamefont {Maquet}}, \bibinfo
  {author} {\bibfnamefont {B.}~\bibnamefont {Carr{\'e}}}, \bibinfo {author}
  {\bibfnamefont {F.}~\bibnamefont {Lepetit}}, \bibinfo {author} {\bibfnamefont
  {J.-F.}\ \bibnamefont {Hergott}}, \bibinfo {author} {\bibfnamefont
  {T.}~\bibnamefont {Ruchon}}, \bibinfo {author} {\bibfnamefont
  {L.}~\bibnamefont {Argenti}}, \bibinfo {author} {\bibfnamefont
  {R.}~\bibnamefont {Ta{\"i}eb}}, \bibinfo {author} {\bibfnamefont
  {F.}~\bibnamefont {Mart{\'i}n}},\ and\ \bibinfo {author} {\bibfnamefont
  {P.}~\bibnamefont {Sali{\`e}res}},\ }\bibfield  {title} {\bibinfo {title}
  {Attosecond dynamics through a {Fano} resonance: Monitoring the birth of a
  photoelectron},\ }\href {https://doi.org/10.1126/science.aah5188} {\bibfield
  {journal} {\bibinfo  {journal} {Science}\ }\textbf {\bibinfo {volume}
  {354}},\ \bibinfo {pages} {734} (\bibinfo {year} {2016})}\BibitemShut
  {NoStop}%
\bibitem [{\citenamefont {Kaldun}\ \emph {et~al.}(2016)\citenamefont {Kaldun},
  \citenamefont {Bl{\"a}ttermann}, \citenamefont {Stoo{\ss}}, \citenamefont
  {Donsa}, \citenamefont {Wei}, \citenamefont {Pazourek}, \citenamefont
  {Nagele}, \citenamefont {Ott}, \citenamefont {Lin}, \citenamefont
  {Burgd{\"o}rfer},\ and\ \citenamefont {Pfeifer}}]{Kaldun2016}%
  \BibitemOpen
  \bibfield  {author} {\bibinfo {author} {\bibfnamefont {A.}~\bibnamefont
  {Kaldun}}, \bibinfo {author} {\bibfnamefont {A.}~\bibnamefont
  {Bl{\"a}ttermann}}, \bibinfo {author} {\bibfnamefont {V.}~\bibnamefont
  {Stoo{\ss}}}, \bibinfo {author} {\bibfnamefont {S.}~\bibnamefont {Donsa}},
  \bibinfo {author} {\bibfnamefont {H.}~\bibnamefont {Wei}}, \bibinfo {author}
  {\bibfnamefont {R.}~\bibnamefont {Pazourek}}, \bibinfo {author}
  {\bibfnamefont {S.}~\bibnamefont {Nagele}}, \bibinfo {author} {\bibfnamefont
  {C.}~\bibnamefont {Ott}}, \bibinfo {author} {\bibfnamefont {C.~D.}\
  \bibnamefont {Lin}}, \bibinfo {author} {\bibfnamefont {J.}~\bibnamefont
  {Burgd{\"o}rfer}},\ and\ \bibinfo {author} {\bibfnamefont {T.}~\bibnamefont
  {Pfeifer}},\ }\bibfield  {title} {\bibinfo {title} {Observing the ultrafast
  buildup of a {Fano} resonance in the time domain},\ }\href
  {https://doi.org/10.1126/science.aah6972} {\bibfield  {journal} {\bibinfo
  {journal} {Science}\ }\textbf {\bibinfo {volume} {354}},\ \bibinfo {pages}
  {738} (\bibinfo {year} {2016})}\BibitemShut {NoStop}%
\bibitem [{\citenamefont {Skou}\ \emph {et~al.}(2021)\citenamefont {Skou},
  \citenamefont {Skov}, \citenamefont {J{\o}rgensen}, \citenamefont {Nielsen},
  \citenamefont {Camacho-Guardian}, \citenamefont {Pohl}, \citenamefont
  {Bruun},\ and\ \citenamefont {Arlt}}]{Skou2021}%
  \BibitemOpen
  \bibfield  {author} {\bibinfo {author} {\bibfnamefont {M.~G.}\ \bibnamefont
  {Skou}}, \bibinfo {author} {\bibfnamefont {T.~G.}\ \bibnamefont {Skov}},
  \bibinfo {author} {\bibfnamefont {N.~B.}\ \bibnamefont {J{\o}rgensen}},
  \bibinfo {author} {\bibfnamefont {K.~K.}\ \bibnamefont {Nielsen}}, \bibinfo
  {author} {\bibfnamefont {A.}~\bibnamefont {Camacho-Guardian}}, \bibinfo
  {author} {\bibfnamefont {T.}~\bibnamefont {Pohl}}, \bibinfo {author}
  {\bibfnamefont {G.~M.}\ \bibnamefont {Bruun}},\ and\ \bibinfo {author}
  {\bibfnamefont {J.~J.}\ \bibnamefont {Arlt}},\ }\bibfield  {title} {\bibinfo
  {title} {Non-equilibrium quantum dynamics and formation of the {Bose}
  polaron},\ }\href {https://doi.org/10.1038/s41567-021-01184-5} {\bibfield
  {journal} {\bibinfo  {journal} {Nat. Phys.}\ }\textbf {\bibinfo {volume}
  {17}},\ \bibinfo {pages} {731} (\bibinfo {year} {2021})}\BibitemShut
  {NoStop}%
\bibitem [{\citenamefont {Wang}\ \emph {et~al.}(2026)\citenamefont {Wang},
  \citenamefont {Bovermann}, \citenamefont {Epelbaum}, \citenamefont {Krebs},
  \citenamefont {Lee}, \citenamefont {Ma},\ and\ \citenamefont
  {Sarkar}}]{Wang2026}%
  \BibitemOpen
  \bibfield  {author} {\bibinfo {author} {\bibfnamefont {C.-W.}\ \bibnamefont
  {Wang}}, \bibinfo {author} {\bibfnamefont {L.}~\bibnamefont {Bovermann}},
  \bibinfo {author} {\bibfnamefont {E.}~\bibnamefont {Epelbaum}}, \bibinfo
  {author} {\bibfnamefont {H.}~\bibnamefont {Krebs}}, \bibinfo {author}
  {\bibfnamefont {D.}~\bibnamefont {Lee}}, \bibinfo {author} {\bibfnamefont
  {Y.-G.}\ \bibnamefont {Ma}},\ and\ \bibinfo {author} {\bibfnamefont
  {A.}~\bibnamefont {Sarkar}},\ }\href@noop {} {\bibinfo {title} {Persistent
  state method for resonances on classical and quantum computers}} (\bibinfo
  {year} {2026}),\ \Eprint {https://arxiv.org/abs/2609.25164} {arXiv:2609.25164
  [nucl-th]} \BibitemShut {NoStop}%
\bibitem [{\citenamefont {Longhi}(2026)}]{Longhi2026}%
  \BibitemOpen
  \bibfield  {author} {\bibinfo {author} {\bibfnamefont {S.}~\bibnamefont
  {Longhi}},\ }\bibfield  {title} {\bibinfo {title} {Boundary-driven
  exceptional points in photonic waveguide lattices},\ }\href
  {https://doi.org/10.1364/OL.589791} {\bibfield  {journal} {\bibinfo
  {journal} {Opt. Lett.}\ }\textbf {\bibinfo {volume} {51}},\ \bibinfo {pages}
  {1740} (\bibinfo {year} {2026})}\BibitemShut {NoStop}%
\bibitem [{\citenamefont {Stey}\ and\ \citenamefont
  {Gibberd}(1972)}]{Stey1972}%
  \BibitemOpen
  \bibfield  {author} {\bibinfo {author} {\bibfnamefont {G.~C.}\ \bibnamefont
  {Stey}}\ and\ \bibinfo {author} {\bibfnamefont {R.~W.}\ \bibnamefont
  {Gibberd}},\ }\bibfield  {title} {\bibinfo {title} {Decay of quantum states
  in some exactly soluble models},\ }\href
  {https://doi.org/10.1016/0031-8914(72)90218-2} {\bibfield  {journal}
  {\bibinfo  {journal} {Physica}\ }\textbf {\bibinfo {volume} {60}},\ \bibinfo
  {pages} {1} (\bibinfo {year} {1972})}\BibitemShut {NoStop}%
\bibitem [{\citenamefont {Milonni}\ \emph {et~al.}(1983)\citenamefont
  {Milonni}, \citenamefont {Ackerhalt}, \citenamefont {Galbraith},\ and\
  \citenamefont {Shih}}]{Milonni1983}%
  \BibitemOpen
  \bibfield  {author} {\bibinfo {author} {\bibfnamefont {P.~W.}\ \bibnamefont
  {Milonni}}, \bibinfo {author} {\bibfnamefont {J.~R.}\ \bibnamefont
  {Ackerhalt}}, \bibinfo {author} {\bibfnamefont {H.~W.}\ \bibnamefont
  {Galbraith}},\ and\ \bibinfo {author} {\bibfnamefont {M.-L.}\ \bibnamefont
  {Shih}},\ }\bibfield  {title} {\bibinfo {title} {Exponential decay,
  recurrences, and quantum-mechanical spreading in a quasicontinuum model},\
  }\href {https://doi.org/10.1103/PhysRevA.28.32} {\bibfield  {journal}
  {\bibinfo  {journal} {Phys. Rev. A}\ }\textbf {\bibinfo {volume} {28}},\
  \bibinfo {pages} {32} (\bibinfo {year} {1983})}\BibitemShut {NoStop}%
\bibitem [{\citenamefont {Gie{\ss}en}\ \emph {et~al.}(1996)\citenamefont
  {Gie{\ss}en}, \citenamefont {Berger}, \citenamefont {Mohs}, \citenamefont
  {Meystre},\ and\ \citenamefont {Yelin}}]{Giessen1996}%
  \BibitemOpen
  \bibfield  {author} {\bibinfo {author} {\bibfnamefont {H.}~\bibnamefont
  {Gie{\ss}en}}, \bibinfo {author} {\bibfnamefont {J.~D.}\ \bibnamefont
  {Berger}}, \bibinfo {author} {\bibfnamefont {G.}~\bibnamefont {Mohs}},
  \bibinfo {author} {\bibfnamefont {P.}~\bibnamefont {Meystre}},\ and\ \bibinfo
  {author} {\bibfnamefont {S.~F.}\ \bibnamefont {Yelin}},\ }\bibfield  {title}
  {\bibinfo {title} {Cavity-modified spontaneous emission: From {Rabi}
  oscillations to exponential decay},\ }\href
  {https://doi.org/10.1103/PhysRevA.53.2816} {\bibfield  {journal} {\bibinfo
  {journal} {Phys. Rev. A}\ }\textbf {\bibinfo {volume} {53}},\ \bibinfo
  {pages} {2816} (\bibinfo {year} {1996})}\BibitemShut {NoStop}%
\bibitem [{\citenamefont {Ferreira}\ \emph {et~al.}(2021)\citenamefont
  {Ferreira}, \citenamefont {Banker}, \citenamefont {Sipahigil}, \citenamefont
  {Matheny}, \citenamefont {Keller}, \citenamefont {Kim}, \citenamefont
  {Mirhosseini},\ and\ \citenamefont {Painter}}]{Ferreira2021}%
  \BibitemOpen
  \bibfield  {author} {\bibinfo {author} {\bibfnamefont {V.~S.}\ \bibnamefont
  {Ferreira}}, \bibinfo {author} {\bibfnamefont {J.}~\bibnamefont {Banker}},
  \bibinfo {author} {\bibfnamefont {A.}~\bibnamefont {Sipahigil}}, \bibinfo
  {author} {\bibfnamefont {M.~H.}\ \bibnamefont {Matheny}}, \bibinfo {author}
  {\bibfnamefont {A.~J.}\ \bibnamefont {Keller}}, \bibinfo {author}
  {\bibfnamefont {E.}~\bibnamefont {Kim}}, \bibinfo {author} {\bibfnamefont
  {M.}~\bibnamefont {Mirhosseini}},\ and\ \bibinfo {author} {\bibfnamefont
  {O.}~\bibnamefont {Painter}},\ }\bibfield  {title} {\bibinfo {title}
  {Collapse and revival of an artificial atom coupled to a structured photonic
  reservoir},\ }\href {https://doi.org/10.1103/PhysRevX.11.041043} {\bibfield
  {journal} {\bibinfo  {journal} {Phys. Rev. X}\ }\textbf {\bibinfo {volume}
  {11}},\ \bibinfo {pages} {041043} (\bibinfo {year} {2021})}\BibitemShut
  {NoStop}%
\bibitem [{\citenamefont {Sergeev}\ \emph {et~al.}(2026)\citenamefont
  {Sergeev}, \citenamefont {Andrianov},\ and\ \citenamefont
  {Zyablovsky}}]{Sergeev2026}%
  \BibitemOpen
  \bibfield  {author} {\bibinfo {author} {\bibfnamefont {T.~T.}\ \bibnamefont
  {Sergeev}}, \bibinfo {author} {\bibfnamefont {E.~S.}\ \bibnamefont
  {Andrianov}},\ and\ \bibinfo {author} {\bibfnamefont {A.~A.}\ \bibnamefont
  {Zyablovsky}},\ }\bibfield  {title} {\bibinfo {title} {Exceptional points of
  arbitrary high orders induced by non-{Markovian} dynamics},\ }\href
  {https://doi.org/10.1103/qldq-y13c} {\bibfield  {journal} {\bibinfo
  {journal} {Phys. Rev. A}\ }\textbf {\bibinfo {volume} {113}},\ \bibinfo
  {pages} {062212} (\bibinfo {year} {2026})}\BibitemShut {NoStop}%
\bibitem [{\citenamefont {Kubo}(1957)}]{Kubo1957}%
  \BibitemOpen
  \bibfield  {author} {\bibinfo {author} {\bibfnamefont {R.}~\bibnamefont
  {Kubo}},\ }\bibfield  {title} {\bibinfo {title} {Statistical-mechanical
  theory of irreversible processes. {I}. {General} theory and simple
  applications to magnetic and conduction problems},\ }\href
  {https://doi.org/10.1143/JPSJ.12.570} {\bibfield  {journal} {\bibinfo
  {journal} {J. Phys. Soc. Jpn.}\ }\textbf {\bibinfo {volume} {12}},\ \bibinfo
  {pages} {570} (\bibinfo {year} {1957})}\BibitemShut {NoStop}%
\bibitem [{\citenamefont {Steinigeweg}\ and\ \citenamefont
  {Gemmer}(2009)}]{Steinigeweg2009}%
  \BibitemOpen
  \bibfield  {author} {\bibinfo {author} {\bibfnamefont {R.}~\bibnamefont
  {Steinigeweg}}\ and\ \bibinfo {author} {\bibfnamefont {J.}~\bibnamefont
  {Gemmer}},\ }\bibfield  {title} {\bibinfo {title} {Density dynamics in
  translationally invariant spin-1/2 chains at high temperatures: A
  current-autocorrelation approach to finite time and length scales},\ }\href
  {https://doi.org/10.1103/PhysRevB.80.184402} {\bibfield  {journal} {\bibinfo
  {journal} {Phys. Rev. B}\ }\textbf {\bibinfo {volume} {80}},\ \bibinfo
  {pages} {184402} (\bibinfo {year} {2009})}\BibitemShut {NoStop}%
\end{thebibliography}%

\section*{End Matter}\phantomsection\label{sec:endmatter}

\appsec{app:kubo}{Derivation of Eq.~\eqref{eq:GC}}Starting from Eq.~\eqref{eq:field}, we first derive the linear response Eq.~\eqref{eq:response}, next evaluate the static response $\chi_0=\beta/4$, and finally take the high-temperature limit to obtain Eq.~\eqref{eq:GC}.

First, in Eq.~\eqref{eq:field}, the perturbation switched on at $t=0$ is $V(t)=-(L/2)f(t)\,n_k$.
Let $\langle\cdots\rangle_0=\Tr[\rho_0\cdots]$ denote the average over the initial thermal state $\rho_0=\ee^{-\beta H}/\Tr[\ee^{-\beta H}]$ (matching $\langle\cdots\rangle$ in Eq.~\eqref{eq:response}).
Under the unitary spin flip $U=\prod_{j=1}^L(2S_j^x)$, which sends $S_j^z\to-S_j^z$, $S_j^y\to-S_j^y$, and $S_j^x\to S_j^x$, the Hamiltonian $H$ of Eq.~\eqref{eq:xxz} is invariant while $n_k\to-n_k$, so $\langle n_k\rangle_0=0$.
To first order in $V(t)$, the Kubo formula~\cite{Kubo1957,Steinigeweg2009} gives
\begin{align}\label{eq:linear}
  \langle n_k(t)\rangle
  &\simeq-\ii\int_0^t\!\dd t'\,\bigl\langle[n_k(t),V(t')]\bigr\rangle_0\nonumber\\
  &=\frac{\ii L}{2}\int_0^t\!\dd s\,\bigl\langle[n_k(s),n_k]\bigr\rangle_0\,f(t-s),
\end{align}
where operators inside $\langle\cdots\rangle_0$ evolve under $H$ alone, $n_k(s)=\ee^{\ii Hs}n_k\ee^{-\ii Hs}$; in the second line we substituted $V(t')$, changed variables to $s=t-t'$, and used stationarity of $\rho_0$, $\langle[n_k(t),n_k(t-s)]\rangle_0=\langle[n_k(s),n_k]\rangle_0$.
With $\omega_c=\omega-\ii\gamma$ (so $-\ii\omega_c=-\gamma-\ii\omega$) and real $f_0$, the field in Eq.~\eqref{eq:field} reads
\begin{align}\label{eq:field_re}
  f(t-s)&=f_0\,\ee^{-\gamma(t-s)}\cos[\omega(t-s)]\nonumber\\
  &=\mathrm{Re}\bigl[f_0\,\ee^{-\ii\omega_c(t-s)}\bigr]\nonumber\\
  &=\mathrm{Re}\bigl[f_0\,\ee^{-\ii\omega_ct}\,\ee^{\ii\omega_cs}\bigr].
\end{align}
Since $n_k$ is Hermitian, $[n_k(s),n_k]$ is anti-Hermitian and $\ii\langle[n_k(s),n_k]\rangle_0$ is real, so $\mathrm{Re}[\cdots]$ can be pulled outside the integral in Eq.~\eqref{eq:linear}:
\begin{align}\label{eq:realpart}
  \langle n_k(t)\rangle
  &\simeq\mathrm{Re}\Bigl[f_0\,\ee^{-\ii\omega_ct}\,\frac{\ii L}{2}\int_0^t\!\dd s\,\bigl\langle[n_k(s),n_k]\bigr\rangle_0\,\ee^{\ii\omega_cs}\Bigr]\nonumber\\
  &=\mathrm{Re}\bigl[\chi_{\omega_c}(t)\,f_0\,\ee^{-\ii\omega_ct}\bigr]\nonumber\\
  &=|\chi_{\omega_c}(t)|\,f_0\,\ee^{-\gamma t}\cos[\omega t-\varphi(t)],
\end{align}
where $\chi_{\omega_c}(t)=|\chi_{\omega_c}(t)|\,\ee^{\ii\varphi(t)}$.
The second line is Eq.~\eqref{eq:response}; the third shows that $|\chi_{\omega_c}(t)|$ is the amplitude ratio and $\varphi(t)$ the phase lag.

Second, we evaluate the high-temperature static response $\chi_0$.
In thermal equilibrium under a weak static field $f_0$, the Hamiltonian is $H_{\mathrm{st}}=H-(L/2)f_0n_k$.
Every term of $H$ in Eq.~\eqref{eq:xxz} is traceless ($\Tr[H]=0$), and spin-flip symmetry gives $\Tr[n_k]=\Tr[Hn_k]=0$.
The partition function therefore satisfies $\Tr[\ee^{-\beta H_{\mathrm{st}}}]=2^L+O(\beta^2)$, and expanding the numerator to first order in $\beta$ yields
\begin{align}\label{eq:static}
  \langle n_k\rangle
  &=\frac{\Tr\bigl[\ee^{-\beta H_{\mathrm{st}}}\,n_k\bigr]}{\Tr\bigl[\ee^{-\beta H_{\mathrm{st}}}\bigr]}\nonumber\\
  &\simeq\frac{1}{2^L}\Tr\Bigl[\Bigl(1-\beta H+\frac{\beta Lf_0}{2}\,n_k\Bigr)n_k\Bigr]
  =\chi_0f_0,
\end{align}
with static susceptibility
\begin{equation}\label{eq:chi0_def}
  \chi_0=\frac{\beta L}{2}\,\frac{\Tr[n_k^2]}{2^L}.
\end{equation}
For $n_k=(2/L)\sum_{j=1}^L\cos(kj)\,S_j^z$, spin-$1/2$ operators obey $\Tr[S_i^zS_j^z]/2^L=\frac{1}{4}\delta_{ij}$, and $\sum_{j=1}^L\cos^2(kj)=L/2$ for integer $q$ and $k=2\pi q/L\neq0,\pi$ (here $k=\pi/4$), so
\begin{align}\label{eq:chi0}
  \frac{\Tr[n_k^2]}{2^L}&=\frac{4}{L^2}\sum_{j=1}^L\cos^2(kj)\,\frac{1}{4}=\frac{1}{2L},\nonumber\\
  \chi_0&=\frac{\beta L}{2}\cdot\frac{1}{2L}=\frac{\beta}{4}.
\end{align}

Finally, we take the high-temperature limit of Eq.~\eqref{eq:response}.
In the exact eigenstates $H|\mu\rangle=E_\mu|\mu\rangle$, with thermal occupations $p_\mu=\ee^{-\beta E_\mu}/\Tr[\ee^{-\beta H}]$ and transition energies $\Omega_{\mu\nu}=E_\nu-E_\mu$, the Heisenberg-picture matrix elements evolve as
\begin{align}\label{eq:nk_me}
  \langle\mu|n_k(s)|\nu\rangle
  &=\ee^{\ii(E_\mu-E_\nu)s}\langle\mu|n_k|\nu\rangle\nonumber\\
  &=\ee^{-\ii\Omega_{\mu\nu}s}\langle\mu|n_k|\nu\rangle.
\end{align}
Inserting a complete set $\sum_\nu|\nu\rangle\langle\nu|=1$ into the commutator and using Hermiticity of $n_k$ ($|\langle\nu|n_k|\mu\rangle|^2=|\langle\mu|n_k|\nu\rangle|^2$) gives
\begin{align}\label{eq:kubo}
  \bigl\langle[n_k(s),n_k]\bigr\rangle_0
  &=\sum_{\mu\nu}p_\mu\,|\langle\mu|n_k|\nu\rangle|^2\bigl(\ee^{-\ii\Omega_{\mu\nu}s}-\ee^{\ii\Omega_{\mu\nu}s}\bigr)\nonumber\\
  &=\sum_{\mu\nu}(p_\mu-p_\nu)\,|\langle\mu|n_k|\nu\rangle|^2\,\ee^{-\ii\Omega_{\mu\nu}s},
\end{align}
where we relabeled $\mu\leftrightarrow\nu$ (so $\Omega_{\nu\mu}=-\Omega_{\mu\nu}$) in the second term.
At high temperature ($\beta\to0$), $\Tr[H]=0$ gives $\Tr[\ee^{-\beta H}]=2^L+O(\beta^2)$, so to first order in $\beta$,
\begin{align}\label{eq:highT}
  p_\mu&\simeq\frac{1-\beta E_\mu}{2^L},\nonumber\\
  p_\mu-p_\nu&\simeq\frac{\beta}{2^L}\,(E_\nu-E_\mu)=\frac{\beta}{2^L}\,\Omega_{\mu\nu}.
\end{align}
This is the only approximation beyond linear response: energies, matrix elements, and phases remain exact.

In terms of $w_{\mu\nu}=|\langle\mu|n_k|\nu\rangle|^2/\Tr[n_k^2]$ (which satisfy $\sum_{\mu\nu}w_{\mu\nu}=1$ since $\sum_{\mu\nu}|\langle\mu|n_k|\nu\rangle|^2=\Tr[n_k^2]$), the normalized infinite-temperature correlation function and its derivative are
\begin{align}\label{eq:Cdef}
  C(s)&=\frac{\Tr[n_k(s)n_k]}{\Tr[n_k^2]}=\sum_{\mu\nu}w_{\mu\nu}\,\ee^{-\ii\Omega_{\mu\nu}s},\nonumber\\
  \dot C(s)&=-\ii\sum_{\mu\nu}w_{\mu\nu}\,\Omega_{\mu\nu}\,\ee^{-\ii\Omega_{\mu\nu}s}.
\end{align}
Substituting Eq.~\eqref{eq:highT} and $|\langle\mu|n_k|\nu\rangle|^2=\Tr[n_k^2]\,w_{\mu\nu}$ into Eq.~\eqref{eq:kubo}, and recognizing $\chi_0$ from Eq.~\eqref{eq:chi0_def}, turns the integrand kernel of Eq.~\eqref{eq:response} into
\begin{align}\label{eq:kernel}
  \frac{\ii L}{2}\bigl\langle[n_k(s),n_k]\bigr\rangle_0
  &\simeq\frac{\ii\beta L}{2}\frac{\Tr[n_k^2]}{2^L}\sum_{\mu\nu}w_{\mu\nu}\,\Omega_{\mu\nu}\,\ee^{-\ii\Omega_{\mu\nu}s}\nonumber\\
  &=\ii\chi_0\sum_{\mu\nu}w_{\mu\nu}\,\Omega_{\mu\nu}\,\ee^{-\ii\Omega_{\mu\nu}s}\nonumber\\
  &=-\chi_0\,\dot C(s).
\end{align}
Inserting Eq.~\eqref{eq:kernel} into Eq.~\eqref{eq:response} and dividing by $\chi_0$ cancels $\beta$ and yields, for $\beta\to0$,
\begin{align}\label{eq:Cs}
  \frac{\chi_{\omega_c}(t)}{\chi_0}
  &=-\int_0^t\!\dd s\,\dot C(s)\,\ee^{\ii\omega_cs}\nonumber\\
  &=\ii\sum_{\mu\nu}w_{\mu\nu}\,\Omega_{\mu\nu}\int_0^t\!\dd s\,\ee^{\ii(\omega_c-\Omega_{\mu\nu})s}.
\end{align}
Evaluating the elementary time integral,
\begin{align}\label{eq:elem_int}
  \ii\int_0^t\!\dd s\,\ee^{\ii(\omega_c-\Omega_{\mu\nu})s}
  &=\frac{\ee^{\ii(\omega_c-\Omega_{\mu\nu})t}-1}{\omega_c-\Omega_{\mu\nu}}\nonumber\\
  &=\frac{1-\ee^{\ii(\omega_c-\Omega_{\mu\nu})t}}{\Omega_{\mu\nu}-\omega_c},
\end{align}
in Eq.~\eqref{eq:Cs} directly gives Eq.~\eqref{eq:GC}, from which $\beta$ has dropped out.
Moreover, the first line of Eq.~\eqref{eq:Cs} shows that the single time-domain record $C(s)$ up to time $t$ fixes $\chi_{\omega_c}(t)/\chi_0$ up to $t$ at every complex frequency $\omega_c$.

\end{document}


\setcounter{secnumdepth}{1}

\title{Supplemental Material for\texorpdfstring{\\}{ }``Time-Domain Quasiparticles from Complex-Frequency Excitation''}
\author{Zhesen Yang}
\affiliation{Department of Physics, Xiamen University, Xiamen 361005, Fujian Province, China}
\affiliation{Asia Pacific Center for Theoretical Physics, Pohang, Republic of Korea}
\author{Jiangping Hu}
\affiliation{Beijing National Laboratory for Condensed Matter Physics and Institute of Physics, Chinese Academy of Sciences, Beijing 100190, China}
\affiliation{New Cornerstone Science Laboratory, Beijing 100190, China}
\maketitle

This Supplemental Material derives Eqs.~\meq{GIt} and~\meq{heff} of the Letter (Secs.~\ref{sec:GIt} and~\ref{sec:heff}), describes how every figure and every number of the Letter is computed, and documents the accompanying code (Secs.~\ref{sec:overview}--\ref{sec:tests}).
Equation, figure, and reference numbers without the letter S are those of the Letter.

\section{Derivation of Eq.~\meq{GIt}}\label{sec:GIt}

Following Eq.~\meq{routeI}, we first integrate out the bath.
Since $t_x=t_1$, the guide and every row of the bath share the same standing waves $\phi_n(x)$ and energies $\varepsilon_n$,
\begin{align}\label{eq:modes}
  \phi_n(x)&=\sqrt{\frac{2}{L_x+1}}\,\sin k_nx,\qquad k_n=\frac{n\pi}{L_x+1},\nonumber\\
  \varepsilon_n&=2t_1\cos k_n,\qquad n=1,\ldots,L_x.
\end{align}
Each guide mode $n$ therefore couples, through $t_\perp$, only to its own chain along $y$, whose sites all have the energy $\varepsilon_n$ and are connected by $t_y$.
Before $t_{R2}$, this chain acts as half-infinite: removing its first site leaves the same chain.
The Green's function $g$ at the first site thus obeys
\begin{equation}\label{eq:g}
  g(u)=\frac{1}{u-t_y^2\,g(u)}=\frac{u-\ii\sqrt{4t_y^2-u^2}}{2t_y^2},
\end{equation}
where $u=z-\varepsilon_n$ is the energy measured from $\varepsilon_n$, and $\mathrm{Im}\,g<0$ for $\mathrm{Im}\,u>0$ fixes the sign of the root.
Integrating out the chains adds $t_\perp^2g$ to the energy of each guide mode,
\begin{equation}\label{eq:HII}
  \HII(z)=\lambda\bigl(|0\rangle\langle x_0|+\mathrm{h.c.}\bigr)
  +\sum_n\bigl[\varepsilon_n+t_\perp^2\,g(z-\varepsilon_n)\bigr]|\phi_n\rangle\langle\phi_n|.
\end{equation}

Next, we integrate out the guide, which leaves the impurity alone, with the effective Hamiltonian $\HI(z)$.
Without the impurity, guide mode $n$ has the Green's function $F(z-\varepsilon_n)$, where
\begin{equation}\label{eq:F}
  F(u)=\frac{1}{u-t_\perp^2\,g(u)}.
\end{equation}
The impurity couples to the middle site $x_0$, where only the $72$ modes with odd $n$ have weight,
\begin{equation}\label{eq:parity}
  |\phi_n(x_0)|^2=\frac{2}{L_x+1}\,\sin^2\frac{n\pi}{2}=
  \begin{cases}
    \dfrac{2}{L_x+1},&n\text{ odd},\\[6pt]
    0,&n\text{ even}.
  \end{cases}
\end{equation}
Before $t_{R1}$, the guide acts as infinite, and the sum over the odd modes becomes an integral,
\begin{equation}\label{eq:Sig}
  \HI(z)=\lim_{L_x\to\infty}\frac{2\lambda^2}{L_x+1}\sum_{n\;\mathrm{odd}}F(z-\varepsilon_n)
  =\frac{\lambda^2}{\pi}\int_0^\pi\!\dd k\,F(z-2t_1\cos k).
\end{equation}

This integral becomes simple because $F(u)$, continued into the lower half-plane, has a single pole.
The pole lies where $u=t_\perp^2g(u)$, and inserting $g=u/t_\perp^2$ into Eq.~\eqref{eq:g} gives
\begin{equation}\label{eq:kappa}
  u^2=-\frac{t_\perp^4}{t_y^2-t_\perp^2}\;\;\Rightarrow\;\;u=-\ii\kappa,\qquad\kappa=\frac{t_\perp^2}{\sqrt{t_y^2-t_\perp^2}}.
\end{equation}
Keeping only this pole, with its residue $Z$, we have
\begin{equation}\label{eq:Z}
  F(u)\simeq\frac{Z}{u+\ii\kappa},\qquad Z=\frac{1}{1-t_\perp^2\,g'(-\ii\kappa)}=\frac{2t_y^2-t_\perp^2}{2(t_y^2-t_\perp^2)}=1.008,
\end{equation}
where $g'(-\ii\kappa)=1/(2t_y^2-t_\perp^2)$ follows by differentiating Eq.~\eqref{eq:g}.
Since $Z$ is close to one, we set $Z\to1$, and Eq.~\eqref{eq:Sig} becomes
\begin{equation}\label{eq:HIclosed}
  \HI(z)\simeq\frac{\lambda^2}{\pi}\int_0^\pi\!\frac{\dd k}{z+\ii\kappa-2t_1\cos k}
  =\frac{\lambda^2}{\sqrt{(z+\ii\kappa)^2-4t_1^2}},
\end{equation}
where the root tends to $z$ at large $|z|$ in the upper half-plane.
The integrals over real $k$ in Eqs.~\eqref{eq:Sig} and~\eqref{eq:HIclosed} hold in the upper half-plane. Below the real axis, where the poles of $\GI$ lie, $\HI(z)$ is not the value of these integrals but their analytic continuation straight down from the real axis.

Finally, we return to the time domain.
We keep only the poles $z_j$ of $\GI(z)$, with residues $R_j$,
\begin{equation}\label{eq:GIexp}
  \GI(z)=\frac{1}{z-\HI(z)}\simeq\sum_j\frac{R_j}{z-z_j}.
\end{equation}
With Eq.~\eqref{eq:HIclosed}, they follow from
\begin{align}\label{eq:poles}
  z_j&=\HI(z_j),\nonumber\\
  R_j&=\frac{1}{1-\partial_z\HI(z_j)}=\frac{\lambda^4}{\lambda^4+z_j^3(z_j+\ii\kappa)},
\end{align}
where the last step uses Eq.~\eqref{eq:HIclosed} and the pole condition, $\sqrt{(z_j+\ii\kappa)^2-4t_1^2}=\lambda^2/z_j$.
For $t>0$, closing the contour in Eq.~\meq{GIt} in the lower half-plane, without the contributions of the cuts, then gives
\begin{equation}\label{eq:GIsum}
  \ii\GI(t)\simeq\sum_jR_j\,\ee^{-\ii z_jt}.
\end{equation}
With this continuation, $\GI(z)$ has three poles.
The first lies on the imaginary axis,
\begin{equation}\label{eq:z1}
  z_1=-\ii\Gamma_1,\qquad\Gamma_1=\frac{\lambda^2}{\sqrt{4t_1^2+(\Gamma_1-\kappa)^2}}\simeq\frac{\lambda^2}{2t_1}.
\end{equation}
The other two are bound states of the impurity and the guide, just outside the guide band.
Without the bath ($\kappa=0$), they lie at the real energies $\pm E_b$, where
\begin{equation}\label{eq:Eb}
  E_b^2\,(E_b^2-4t_1^2)=\lambda^4,\qquad E_b^2=2t_1^2+\sqrt{4t_1^4+\lambda^4}.
\end{equation}
The bath makes them decay: to first order in $\kappa$, the decay rate is $\kappa$ times their weight $1-R_2$ on the guide,
\begin{equation}\label{eq:GIpoles}
  z_{2,3}\simeq\pm E_b-\ii\kappa(1-R_2),\qquad R_2\simeq\frac{\lambda^4}{\lambda^4+E_b^4}.
\end{equation}
With $z_{2,3}=\pm\omega_2-\ii\Gamma_2$, and without the small imaginary parts of $R_{2,3}$ (below $3\times10^{-4}$), Eq.~\eqref{eq:GIsum} becomes the second line of Eq.~\meq{GIt}: $z_1$ gives the decay, and the pair $z_{2,3}$ gives the small oscillations.
These formulas yield $\Gamma_1=0.538$ ($0.541$ with the full $F$), $R_1=0.993$, $\omega_2\simeq E_b=6.024$, $\Gamma_2=0.0625$, and $R_2=0.008$.

\section{Derivation of Eq.~\meq{heff}}\label{sec:heff}

On plateau II, only the bath is integrated out and the guide stays finite, so that the effective Hamiltonian is $\HII(z)$ of Eq.~\eqref{eq:HII}.
Replacing $F(u)$ by $1/(u+\ii\kappa)$, as in Eq.~\eqref{eq:HIclosed}, means that every guide mode leaks into the bath at the same rate,
\begin{equation}\label{eq:shift}
  t_\perp^2\,g(z-\varepsilon_n)\simeq-\ii\kappa.
\end{equation}
This is the non-Hermitian approximation.
Since the standing waves are the eigenstates of the guide and form a complete set, Eq.~\eqref{eq:HII} then becomes
\begin{align}\label{eq:HIIheff}
  \HII(z)&\simeq\lambda\bigl(|0\rangle\langle x_0|+\mathrm{h.c.}\bigr)+\sum_n(\varepsilon_n-\ii\kappa)|\phi_n\rangle\langle\phi_n|\nonumber\\
  &=\lambda\bigl(|0\rangle\langle x_0|+\mathrm{h.c.}\bigr)+t_1\sum_x\bigl(|x\rangle\langle x{+}1|+\mathrm{h.c.}\bigr)
  -\ii\kappa\sum_x|x\rangle\langle x|,
\end{align}
which is $\Heff$ of Eq.~\meq{heff} and no longer depends on $z$.
This approximation shifts the poles of $\GII$ by less than $4\times10^{-4}$ and changes the response computed from them, Eq.~\meq{chi} at $\omega_c=-0.025\ii$, by less than $1\%$ at all times.

\section{Overview of the code}\label{sec:overview}

\begin{figure}[h]
  \centering
  \begin{tikzpicture}[>={Stealth[length=2mm]},node distance=8mm and 9mm,
      box/.style={draw=black!55,rounded corners=2pt,align=center,inner sep=5pt,font=\small,minimum height=12mm},
      ex/.style={box,fill=red!7},qp/.style={box,fill=blue!7}]
    \node[ex] (H) {Hamiltonian\\Eqs.~\meq{H}, \meq{xxz}};
    \node[ex,right=of H] (E) {exact levels\\\code{impurity.py}\\\code{spin_chain.py}};
    \node[ex,right=of E] (X) {record $X(s)$\\$\ii G(s)$ or $C(s)$};
    \node[ex,right=of X] (R) {exact response\\$\chi_{\omega_c}(t)$\\\code{response.py}};
    \node[qp,below=of X] (P) {extracted poles $z_l,R_l$\\\code{extraction.py}};
    \node[qp,right=of P] (Q) {response of the poles\\\code{response.py}};
    \node[qp,left=of P] (T) {effective theories\\(impurity model)\\\code{effective_theory.py}};
    \draw[->] (H)--(E); \draw[->] (E)--(X); \draw[->] (X)--(R); \draw[->] (X)--(P); \draw[->] (P)--(Q);
    \draw[->] (H.south) |- (T.west); \draw[<->,dashed] (T)--node[above,font=\scriptsize]{}(P); \draw[<->,dashed] (R)--(Q);
  \end{tikzpicture}
  \caption{\label{fig:flow}Steps of the calculation and the modules of the code that carry them out. Solid arrows: order of the steps. Dashed arrows: comparisons made in the Letter.}
\end{figure}
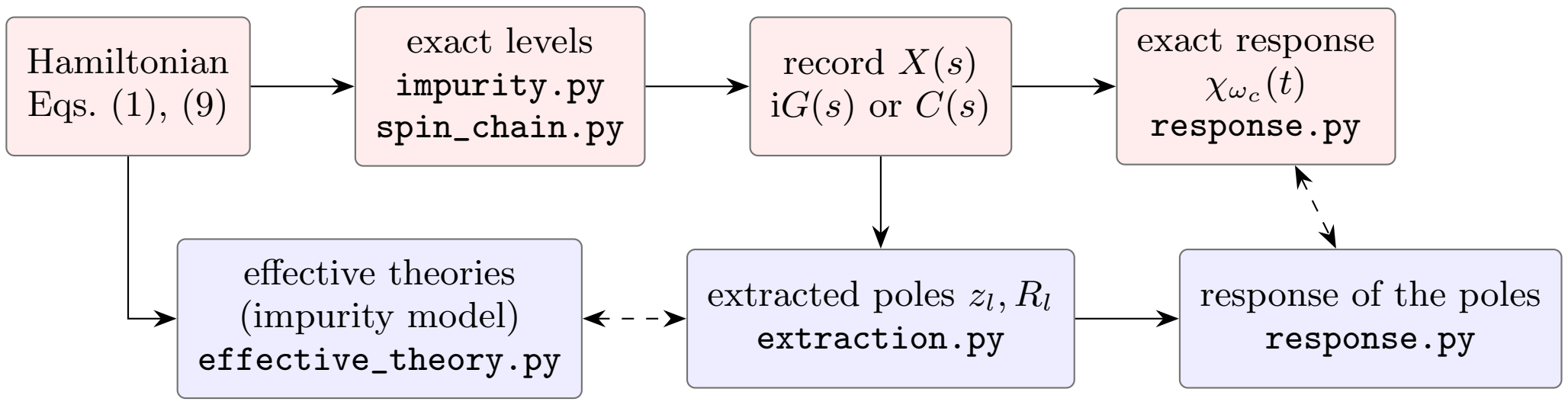

The Letter studies two models, an impurity coupled to a finite guide and bath [Eq.~\meq{H}] and an interacting spin chain [Eq.~\meq{xxz}].
Both are treated in the same four steps, shown in Fig.~\ref{fig:flow}: exact levels, a time-domain record, the poles extracted from this record, and the response to the drive, computed once from the exact levels and once from the poles.

The code is part of this Supplemental Material. It is a Python package, \code{tdqp}, with one script for each figure.
It needs only NumPy, SciPy, and Matplotlib.
The parameters of the models, drives, and extractions and the ranges of the maps are collected in \code{tdqp/params.py}; the other ranges of the plots are set in the figure scripts.
Table~\ref{tab:files} lists the commands; they are run from the top folder of the code.

\begin{table}[h]
  \caption{\label{tab:files}Scripts. The exact data are stored in \code{data/} and are computed again if a file is missing (about one minute for the impurity model and for each coupling of the spin chain on a computer with 16 cores).}
  \begin{ruledtabular}
  \begin{tabular}{lll}
    Command & Result & Model \\ \hline
    \code{python3 scripts/fig1.py} & Fig.~\mfig{main}(b) & impurity \\
    \code{python3 scripts/fig2.py} & Figs.~\mfig{spectrum}(b) and \mfig{spectrum}(c) & impurity \\
    \code{python3 scripts/fig3.py} & Figs.~\mfig{plateaus}(a)--\mfig{plateaus}(c) & impurity \\
    \code{python3 scripts/fig4.py} & Figs.~\mfig{chain}(a)--\mfig{chain}(g) & spin chain \\
    \code{python3 scripts/check_impurity.py} & numbers quoted for the impurity model (Table~\ref{tab:numbers}) & impurity \\
    \code{python3 scripts/check_chain.py} & numbers quoted for the spin chain (Table~\ref{tab:numbers}) & spin chain \\
    \code{python3 scripts/number_of_poles.py} & dependence on the number of poles (Sec.~\ref{sec:chain}) & spin chain \\
    \code{python3 tests/test_impurity.py} & tests against independent calculations (Sec.~\ref{sec:tests}) & impurity \\
    \code{python3 tests/test_chain.py} & tests against independent calculations (Sec.~\ref{sec:tests}) & spin chain \\
  \end{tabular}
  \end{ruledtabular}
\end{table}

Figures~\mfig{main}(a) and \mfig{spectrum}(a), and the observer and the bar of levels in Fig.~\mfig{main}(b), are sketches and contain no data.

\section{Impurity model (Figs.~1--3)}\label{sec:impurity}

\step{Step 1. Exact levels $E_n$ and weights $w_n$.}
We use no approximation here.
The standing waves $\phi_n(x)$ of Eq.~\eqref{eq:modes} diagonalize the guide and every row of the bath at once, because $t_x=t_1$.
Guide mode $n$, with energy $\varepsilon_n$, then couples only to its own bath chain of $L_y$ sites.
All these chains are the same tridiagonal matrix of dimension $L_y+1$, with zero diagonal and hoppings $(t_\perp,t_y,\dots,t_y)$, shifted by $\varepsilon_n$.
We diagonalize this matrix once, which gives its eigenvalues $\tau_j$ and the amplitudes $\alpha_j$ of its eigenvectors on the guide mode.
Only the $72$ modes with odd $n$ reach the impurity [Eq.~\eqref{eq:parity}].
The impurity thus couples to the $72\times1201=86\,472$ states with
\begin{equation}
  d_{nj}=\varepsilon_n+\tau_j,\qquad b_{nj}=\lambda\,|\phi_n(x_0)|\,\alpha_j,\qquad |\phi_n(x_0)|^2=\frac{2}{L_x+1},
\end{equation}
where the sign of $\phi_n(x_0)$ is absorbed into the guide mode.
Together with the impurity itself, this gives the $86\,473$ even-parity levels. They are the roots of
\begin{equation}\label{eq:secular}
  E=\sum_{n\,\mathrm{odd}}\sum_j\frac{b_{nj}^2}{E-d_{nj}},\qquad
  w=|\langle0|E\rangle|^2=\biggl[1+\sum_{n\,\mathrm{odd}}\sum_j\frac{b_{nj}^2}{(E-d_{nj})^2}\biggr]^{-1}.
\end{equation}
Exactly one root lies between two neighboring $d_{nj}$, and one lies beyond each end.
Each root is found by a bracketed iteration as its distance from the nearest $d_{nj}$, which keeps small weights accurate.\\
\emph{Code:} \code{impurity.py}: \code{guide_modes}, \code{bath_chain_modes}, \code{even_sector_arrowhead}, \code{arrowhead_eigensystem}, combined in \code{exact_levels}.

\step{Step 2. Propagator and spectral function.}
The sums over all $86\,473$ levels,
\begin{equation}
  \ii G(t)=\sum_nw_n\ee^{-\ii E_nt},\qquad
  A_\eta(\omega)=\frac{\eta}{\pi}\sum_n\frac{w_n}{(\omega-E_n)^2+\eta^2},
\end{equation}
are evaluated directly. The amplitude $\ii G(t)$ is real because the levels and their weights are symmetric about zero.\\
\emph{Code:} \code{impurity.py}: \code{impurity_amplitude}, \code{spectral_function}.

\step{Step 3. Effective theories.}
For $\GI$ we keep the full $F(u)$ of Eq.~\eqref{eq:F} and integrate Eq.~\eqref{eq:Sig} numerically.
Below the real axis, the functions are continued from the upper half-plane straight down, so that all cuts run straight down.
With $v=\cos k$, the integral runs from $v=-1$ to $1$ with the weight $1/\sqrt{1-v^2}$.
For $\mathrm{Im}\,z<0$ we bend the path of $v$ such that $u=z-2t_1v$ goes straight up from $z+2t_1$, crosses above the real axis, and goes straight down to $z-2t_1$. It then meets none of the cuts of $F$, and the pole of $F$ at $u=-\ii\kappa$ is integrated in closed form.
The poles solve $z_j=\HI(z_j)$ by Newton's method, and the residues are $R_j=1/[1-\partial_z\HI(z_j)]$, the first equality for $R_j$ in Eq.~\eqref{eq:poles}.
This gives the numbers below Eq.~\meq{GIt} and the dashed line of Fig.~\mfig{plateaus}(a); the closed formulas of Sec.~\ref{sec:GIt} give the same numbers at the digits quoted, except for $\Gamma_1$, as stated there.
For $\GII$ we use $\Heff$ of Eq.~\meq{heff}, projected onto the impurity and the $72$ modes with odd $n$.
It is a complex symmetric $73\times73$ matrix with $73$ different eigenvalues $z_j$ and eigenvectors $v_j$, so that
\begin{equation}
  \GII(z)\simeq\sum_{j=1}^{73}\frac{R_j}{z-z_j},\qquad R_j=\frac{\langle0|v_j\rangle^2}{v_j^{\mathsf T}v_j}.
\end{equation}
\emph{Code:} \code{effective_theory.py}: \code{bath_green} [Eq.~\eqref{eq:g}], \code{guide_mode_green} [Eq.~\eqref{eq:F}], \code{h_eff_one} [Eq.~\eqref{eq:Sig}], \code{poles_one} [Eqs.~\eqref{eq:GIexp}, \eqref{eq:poles}], \code{green_one} [$\GI(z)$], \code{h_eff_matrix_even} [Eq.~\meq{heff}], \code{poles_of_matrix}. The poles of $\GII$ with the $z$-dependent $\HII(z)$ of Eq.~\eqref{eq:HII}, used to test Eq.~\eqref{eq:shift}, come from \code{poles_two}.

\step{Step 4. Response.}
Equations~\meq{chi_exact} and \meq{chi} have the same form,
\begin{equation}\label{eq:chi}
  \chi_{\omega_c}(t)=\sum_j\frac{a_j}{\omega_c-\zeta_j}\Bigl[1-\ee^{\ii(\omega_c-\zeta_j)t}\Bigr],
\end{equation}
with $(\zeta_j,a_j)=(E_n,w_n)$ for the exact response and $(z_j,R_j)$ for poles, so that one function evaluates both.\\
\emph{Code:} \code{response.py}: \code{response_from_poles}; its time-independent term $\sum_ja_j/(\omega_c-\zeta_j)$ is \code{steady_response}.

\step{Step 5. Poles from the record.}
The record is $X(s)=\ii G(s)$ at $s=0,h,\dots,t$ with $h=0.2$ and $X(0)=1$. The poles are extracted as described in Sec.~\ref{sec:extraction}, with $m=1$ at $t=20$ and $m=73$ at $t=250$.

\section{Extraction of the poles}\label{sec:extraction}

This section spells out the method [\refMethod] used for both models after Eq.~\meq{psi}.
Let $X_a=X(ah)$, $a=0,\dots,M-1$, be the samples of the whole record $[0,t]$, so that $M=t/h+1$.

(i)~Divide the record by the envelope of the drive, $y_a=X_a\,\ee^{\gamma ah}$.

(ii)~Form the Hankel matrix $Y_{ab}=y_{a+b}$ with $N=\lfloor M/2\rfloor$ rows and $M-N+1$ columns, which uses every sample.

(iii)~Compute its singular-value decomposition and keep the $m$ largest singular values. The corresponding left singular vectors are the columns of $U$.

(iv)~Let $U_\uparrow$ ($U_\downarrow$) be $U$ without its last (first) row. For a sum of $m$ exponentials, $U_\downarrow=U_\uparrow\Phi$, and the eigenvalues $q_l$ of $\Phi$ give the poles. We solve for $\Phi$ by least squares and take
\begin{equation}
  z_l=\frac{\ii}{h}\ln q_l-\ii\gamma ,
\end{equation}
with the principal branch of the logarithm.

(v)~Fit the residues $R_l$ by linear least squares to the weighted record, $y_a\simeq\sum_lR_l\,\ee^{-\ii(z_l+\ii\gamma)ah}$.

(vi)~For the spin chain only: if a pole of step (iv) has $\mathrm{Im}\,z_l>0$, all poles are fitted again to $y_a$ with the bound $\mathrm{Im}\,z_l\le0$ [\refSampling]. Since the record is real, the poles are parametrized as pairs $\pm x-\ii\Gamma$ and single poles $-\ii\Gamma$ with $\Gamma\ge0$, and the residues are eliminated by step (v) at each iteration. The fit is started from the poles of step (iv), with the growing ones either moved onto the real axis or reflected about it, and the better of the two results is kept (\code{least_squares} of SciPy, with Jacobian scaling and all tolerances at $10^{-14}$; poles with $|\mathrm{Re}\,z_l|\le10^{-8}$ count as imaginary).

\emph{Code:} \code{extraction.py}: \code{extract_poles} carries out all steps; \code{hankel_matrix} is step (ii), \code{shift_invariant_poles} steps (iii) and (iv), \code{fit_residues} step (v), and \code{constrained_poles} step (vi). In \code{scripts/_common.py}, \code{impurity_record} and \code{chain_record} prepare the records, and \code{impurity_poles} and \code{chain_poles} extract the poles from them.

\begin{table}[h]
  \caption{\label{tab:extraction}Settings of the four extractions. The matrix is that of step (ii).}
  \begin{ruledtabular}
  \begin{tabular}{lccccccl}
    Model & record $X(s)$ & $[0,t]$ & $h$ & $\gamma$ & Hankel matrix & $m$ & used in \\ \hline
    impurity & $\ii G(s)$ & $[0,20]$ & $0.2$ & $0.025$ & $50\times52$ & $1$ & Figs.~\mfig{main}(b), \mfig{plateaus}(b), \mfig{plateaus}(c) \\
    impurity & $\ii G(s)$ & $[0,250]$ & $0.2$ & $0.025$ & $625\times627$ & $73$ & Figs.~\mfig{main}(b), \mfig{plateaus}(b), \mfig{plateaus}(c) \\
    chain, $\lambda=0.6$ & $C(s)$ & $[0,18]$ & $0.125$ & $0.2$ & $72\times74$ & $8$ & Fig.~\mfig{chain}(d) \\
    chain, $\lambda=1.5$ & $C(s)$ & $[0,24]$ & $0.125$ & $0.2$ & $96\times98$ & $10$ & Fig.~\mfig{chain}(g) \\
  \end{tabular}
  \end{ruledtabular}
\end{table}

For the record $[0,250]$, the singular values drop by a factor of $16.9$ after the $71$st [\refRank].
Indeed, two of the $73$ extracted poles correspond to no pole of $\GII$: they lie at $z=\pm2.039-0.008\ii$ and have weight $|R_l|=6\times10^{-9}$.
With $m=71$ instead, the $13$ poles of Fig.~\mfig{plateaus}(c) move by less than $10^{-8}$, and no curve changes visibly.

\section{Spin chain (Fig.~4)}\label{sec:chain}

\step{Step 1. Exact levels and matrix elements.}
The Hamiltonian \meq{xxz} conserves the magnetization and the momentum $2\pi q/L$.
For every translation orbit of the $S^z$ basis we choose a representative $r$ with period $P_r$ and use the states
\begin{equation}
  |r,q\rangle=\frac1{\sqrt{P_r}}\sum_{n=0}^{P_r-1}\ee^{-2\pi\ii qn/L}\,T^n|r\rangle,
\end{equation}
where $T$ moves every spin by one site, from $j$ to $j+1$, and $qP_r$ must be a multiple of $L$.
If a spin exchange turns $r$ into $T^nr'$, it contributes $\tfrac12\sqrt{P_r/P_{r'}}\,\ee^{2\pi\ii qn/L}$ to $\langle r',q|H|r,q\rangle$.
We diagonalize all nonempty blocks, $242$ of the $17\times16$, which together contain all $65\,536$ states.

The operator $n_k=(S_k+S_{-k})/L$, with $S_k=\sum_j\ee^{\ii kj}S_j^z$, is diagonal in the $S^z$ basis. Since $T$ moves the spins from $j$ to $j+1$, $S_k$ lowers $q$ by $kL/2\pi=2$ (modulo $L$) and thus connects each momentum block to only one other.
With the eigenvectors $u$ of two connected blocks, its matrix elements are $\langle\mu|S_k|\nu\rangle=\sum_ru_\mu(r)^*\,S_k(r)\,u_\nu(r)$, where $S_k(r)$ is the value of $S_k$ on the representative $r$.\\
\emph{Code:} \code{spin_chain.py}: \code{build_orbits}, \code{momentum_block}, \code{spectral_blocks}.

\step{Step 2. Correlation function.}
By translation symmetry, $\Tr[S_k(s)S_k]=\Tr[S_{-k}(s)S_{-k}]=0$. Only the products of opposite momenta remain, and Eq.~\meq{Cdef} becomes
\begin{equation}
  C(s)=\frac{\mathrm{Re}\sum_{\mu\nu}|\langle\mu|S_k|\nu\rangle|^2\,\ee^{-\ii\Omega_{\mu\nu}s}}{\sum_{\mu\nu}|\langle\mu|S_k|\nu\rangle|^2},\qquad \Omega_{\mu\nu}=E_\nu-E_\mu .
\end{equation}
$C(s)$ and $\dot C(s)$ are summed over all pairs of levels for $0\le s\le60$ in steps of $1/64$.\\
\emph{Code:} \code{spin_chain.py}: \code{correlation}.

\step{Step 3. Exact response.}
Instead of summing Eq.~\meq{GC} over all pairs of levels for every $\omega$, $\gamma$, and $t$, we evaluate the equivalent integral, Eq.~\meq{Cs}, with Simpson's rule on this grid, which gives the response at every second point. (If a term of Eq.~\meq{GC} has $\Omega_{\mu\nu}=\omega_c$, which can happen only for $\gamma=0$, its limit $\ii w_{\mu\nu}\Omega_{\mu\nu}t$ is meant.) The maps use steps of $1/8$ in $t$ and $0.01$ in $\omega$.\\
\emph{Code:} \code{response.py}: \code{response_from_record}; \code{scripts/fig4.py}: \code{exact_response}.

\step{Step 4. Poles and their response.}
The record is $X(s)=C(s)$, and the settings are those of Table~\ref{tab:extraction}. With the poles $z_l$ and residues $R_l$ in place of $\Omega_{\mu\nu}$ and $w_{\mu\nu}$, Eq.~\meq{GC} becomes
\begin{equation}
  \frac{\chi^{\mathrm{poles}}_{\omega_c}(t)}{\chi_0}=\sum_l\frac{-z_lR_l}{\omega_c-z_l}\Bigl[1-\ee^{\ii(\omega_c-z_l)t}\Bigr],
\end{equation}
which is Eq.~\eqref{eq:chi} with $a_l=-z_lR_l$. Table~\ref{tab:poles} lists the poles.
For $\lambda=0.6$ no pole grows, and step (vi) of Sec.~\ref{sec:extraction} is not used.
For $\lambda=1.5$ one pair grows before step (vi) and ends on the bound, $\mathrm{Im}\,z_l=0$.
Poles with $-\mathrm{Im}\,z_l<\gamma$ grow relative to the drive; those of Fig.~\mfig{chain}(g) produce its growth at late times.\\
\emph{Code:} \code{response.py}: \code{chain_amplitudes}, \code{response_from_poles}; \code{scripts/fig4.py}: \code{pole_response}.

\begin{table}[h]
  \caption{\label{tab:poles}Poles of $C(s)$ used in Figs.~\mfig{chain}(d) and \mfig{chain}(g), ordered by $|R_l|$. Printed by \code{scripts/check_chain.py}.}
  \begin{ruledtabular}
  \begin{tabular}{cc@{\qquad\qquad}cc}
    \multicolumn{2}{c}{Fig.~\mfig{chain}(d), $\lambda=0.6$} & \multicolumn{2}{c}{Fig.~\mfig{chain}(g), $\lambda=1.5$} \\
    $z_l$ & $|R_l|$ & $z_l$ & $|R_l|$ \\ \hline
    $\pm0.6795-0.2475\ii$ & $0.418$ & $-0.4260\ii$ & $1.214$ \\
    $-0.7627\ii$ & $0.210$ & $\pm0.8291-1.7591\ii$ & $0.201$ \\
    $\pm0.4110-0.2641\ii$ & $0.177$ & $-0.1297\ii$ & $0.154$ \\
    $-0.5748\ii$ & $0.040$ & $\pm0.7920-0.2185\ii$ & $0.0084$ \\
    $\pm1.1402-0.2576\ii$ & $0.0062$ & $\pm0.5512$ (on the bound) & $0.0006$ \\
    & & $\pm1.6151-0.0490\ii$ & $0.00006$ \\
  \end{tabular}
  \end{ruledtabular}
\end{table}

\step{Step 5. Accuracy and number of poles.}
The accuracy of $5\%$ [\refSampling] refers to
\begin{equation}
  \epsilon(t)=\frac{\max_{\omega,\,t'\le t}\,\bigl|\chi^{\mathrm{poles}}_{\omega_c}(t')-\chi^{\mathrm{exact}}_{\omega_c}(t')\bigr|}{\max_{\omega,\,t'\le t}\,\bigl|\chi^{\mathrm{exact}}_{\omega_c}(t')\bigr|},\qquad 0\le\omega\le2 .
\end{equation}
The maxima include all times from zero and are taken in steps of $0.005$ in $\omega$.
After $t=1$, $\epsilon(t)$ first exceeds $5\%$ at $t=32.1$ for Fig.~\mfig{chain}(d) and at $t=31.9$ for Fig.~\mfig{chain}(g); earlier crossings are ignored because both responses start from zero.
The largest deviation of the poles from the weighted record $y_a$ of Sec.~\ref{sec:extraction} is $2.8\times10^{-5}$ for Fig.~\mfig{chain}(d) and $3.8\times10^{-4}$ for Fig.~\mfig{chain}(g).
In both cases, $m$ is the smallest even number of poles that reproduces the record within $5\times10^{-4}$; with two poles fewer, the largest deviation is $6.6\times10^{-4}$ and $1.7\times10^{-3}$.
For $\lambda=0.6$, the time $t=32.1$ and the leading pair of poles hardly depend on the number of poles: $m=7$ to $12$ give $32.1$ to $32.4$ and $\pm(0.67$--$0.68)-(0.24$--$0.25)\ii$.
For $\lambda=1.5$, the bounded fit has several local minima and the time depends on $m$: $m=8$ to $12$ give $27$ to $32$. For $m=9$, rounding errors of the record decide which minimum is found; for $m=10$, used here, the result is stable.\\
\emph{Code:} \code{response.py}: \code{accuracy}; \code{scripts/check_chain.py}: \code{horizon}; \code{scripts/number_of_poles.py}: \code{record_error}.

\section{Figures and numbers of the Letter}

\begin{table}[t]
  \caption{\label{tab:panels}What each panel shows and how it is computed. ``Exact'' means Eq.~\eqref{eq:chi} with all exact levels for the impurity model, and Eq.~\meq{GC} with all exact levels for the spin chain. Steps refer to Secs.~\ref{sec:impurity} and \ref{sec:chain}.}
  \renewcommand{\arraystretch}{1.08}\setlength{\tabcolsep}{4pt}
  \begin{ruledtabular}
  \begin{tabular}{L{0.085\textwidth}L{0.55\textwidth}L{0.31\textwidth}}
    Panel & Quantity and parameters & Steps and functions \\ \hline
    \mfig{main}(b), bottom & Red: exact $|\chi_{\omega_c}(t)|$ at $\omega_c=-0.025\ii$, drawn up to $t=309.5$. Black (blue): Eq.~\meq{chi} with the one pole ($73$ poles) extracted at $t=20$ ($250$), $0\le t\le700$. Shading: first interval with the exact curve within $5\%$ of the time-independent term of a dashed line: $1.924$ ($5.6<t<24.7$), $4.866$ ($106.4<t<298.7$). & Steps 1, 4, 5; \code{response_from_poles}, \code{steady_response}; \code{scripts/fig1.py}: \code{plateau_interval} \\
    \mfig{main}(b), top & Curves: exact $|\chi_{\omega_c}(t)|$ at $t=20$ (black) and $250$ (blue) for $|\omega|\le1.5$, $\gamma=0.025$. Crosses: extracted poles, with the depth enlarged about six times. & Steps 1, 4, 5 \\
    \mfig{spectrum}(b) & $E_n$ and $w_n$ of all $86\,473$ levels. & Step 1; \code{exact_levels} \\
    \mfig{spectrum}(c) & Red: $A_\eta(\omega)$ for $|\omega|\le1.5$. Circles: exact $-\mathrm{Im}\,\chi_{\omega_c}(t)/\pi$ at $t=20$ and $250$, $\gamma=0.025$, $\omega=-1.4,-1.2,\dots,1.4$. Lines: $-\mathrm{Im}\,\GI(\omega_c)/\pi$ with the full $F$ and $-\mathrm{Im}\,\GII(\omega_c)/\pi$ with $\Heff$. & Steps 1--4; \code{spectral_function}, \code{green_one}, \code{poles_of_matrix} \\
    \mfig{plateaus}(a) & Red: exact $\ii G(t)$ for $0\le t\le28$. Blue: Eq.~\meq{GIt} with the three poles of the full $F$ and the real part of $R_2$. & Steps 1--3; \code{impurity_amplitude}, \code{poles_one} \\
    \mfig{plateaus}(b) & Exact $|\chi_{\omega_c}(t)|$, $\gamma=0.025$, for $|\omega|\le1.5$ and $0\le t\le300$. Circles: extracted $\mathrm{Re}\,z_l$. & Steps 1, 4, 5 \\
    \mfig{plateaus}(c) & Circles: extracted poles. Crosses: $z_1$ of $\GI$ and the eigenvalues of $\Heff$. Right: every $110$th even-parity level with $|E_n|\le1.5$. & Steps 1, 3, 5; \code{extract_poles}, \code{poles_one}, \code{poles_of_matrix} \\
    \mfig{chain}(a)--(c) & Exact $|\chi_{\omega_c}(t)|/\chi_0$, $\lambda=0.6$, $\gamma=0,\,0.15,\,0.2$, for $|\omega|\le1.5$ and $0\le t\le60$, as in all maps of this figure. & Steps 1--3; \code{correlation}, \code{response_from_record} \\
    \mfig{chain}(d) & Response of the eight poles from $[0,18]$, $\gamma=0.2$. & Step 4; \code{chain_poles}, \code{pole_response} \\
    \mfig{chain}(e), (f) & As (a) and (c), with $\lambda=1.5$. & Steps 1--3 \\
    \mfig{chain}(g) & Response of the ten poles from $[0,24]$, $\gamma=0.2$. & Step 4; \code{chain_poles}, \code{pole_response} \\
  \end{tabular}
  \end{ruledtabular}
\end{table}

Table~\ref{tab:panels} lists, for each panel, the quantity shown, its parameters, and the steps and functions behind it.
Table~\ref{tab:numbers} compares the main numbers; \code{check_impurity.py} and \code{check_chain.py} print the complete lists.
The time axis of Figs.~\mfig{main}(b) and \mfig{plateaus}(b) is linear in $\ln(1+t/4)$ (\code{plotting.py}: \code{log_time}).
The color scales end at $5$ in Fig.~\mfig{plateaus}(b) and at $6$ in Fig.~\mfig{chain}.

\begin{table}[t]
  \caption{\label{tab:numbers}Main numbers in the Letter (and Secs.~\ref{sec:GIt}--\ref{sec:heff}) and from the code. Peaks of $A_\eta(\omega)$ are counted if their prominence exceeds $10^{-3}$.}
  \begin{ruledtabular}
  \begin{tabular}{lll}
    Quantity & Text & Code \\ \hline
    levels: total; even parity & $171\,744$; $86\,473$ & $171\,744$; $86\,473$ \\
    peaks of $A_\eta(\omega)$ in Fig.~\mfig{spectrum}(c) at $\eta=0.2$; $0.1$; $0.02$ & one; three; more than a dozen & $1$; $3$; $13$ \\
    $\Gamma_1$; $R_1$ (full $F$) & $0.541$; $0.993$ & $0.5408$; $0.9929$ \\
    $\omega_2$; $\Gamma_2$; $R_2$ (full $F$) & $6.02$; $0.062$; $0.008$ & $6.0244$; $0.06247$; $0.0080$ \\
    $\Gamma_1$, Eq.~\eqref{eq:z1} & $0.538$ & $0.5383$ \\
    $\kappa$; $Z$ & $0.063$; $1.008$ & $0.06299$; $1.0079$ \\
    largest deviation of $\GI(\omega_c)$; $\GII(\omega_c)$ (with $\Heff$) from the response & about $1\%$ & $0.2\%$; $0.9\%$ \\
    the same for the imaginary parts shown in Fig.~\mfig{spectrum}(c) & about $1\%$ & $0.4\%$; $0.9\%$ \\
    pole extracted at $t=20$ & $-0.547\ii$ & $-0.5469\ii$ \\
    poles at $t=250$, $|\mathrm{Re}\,z|<1.5$: distance from those of $\Heff$ & within $4\times10^{-4}$ & $3.2\times10^{-4}$ \\
    poles at $t=250$, $|\mathrm{Re}\,z|<1.5$: distance from those of $\GII$, Eq.~\meq{GII} & within $10^{-6}$ & $5.3\times10^{-7}$ \\
    shift of the poles of $\GII$ by Eq.~\eqref{eq:shift} & less than $4\times10^{-4}$ & $3.75\times10^{-4}$ \\
    change of Eq.~\meq{chi} at $\omega_c=-0.025\ii$ by Eq.~\eqref{eq:shift}, all $t$ & less than $1\%$ & $0.5\%$ \\
    spin chain, $\lambda=0.6$: leading pair & $\pm0.68-0.25\ii$ & $\pm0.6795-0.2475\ii$ \\
    spin chain, $\lambda=0.6$: after $t=1$, error first above $5\%$ at & $t\simeq32$ & $32.1$ \\
    spin chain, $\lambda=1.5$: leading pole & $-0.4\ii$ & $-0.426\ii$ \\
    spin chain, $\lambda=1.5$: after $t=1$, error first above $5\%$ at & $t\simeq32$ & $31.9$ \\
  \end{tabular}
  \end{ruledtabular}
\end{table}

\section{Tests}\label{sec:tests}

The tests compare the code with calculations that do not share its steps.

\emph{Impurity model} (\code{tests/test_impurity.py}).
(i)~Levels and weights from Eq.~\eqref{eq:secular} agree with the full diagonalization of Eq.~\meq{H} on three small lattices, within $10^{-12}$.
(ii)~At full size, the moments $\sum_nw_nE_n^p$ for $p=0,1,2,4$ equal those obtained by counting closed walks on the lattice.
(iii)~At full size, $G(t)$ from the levels agrees within $10^{-11}$ up to $t=330$ with a direct time evolution on all $171\,744$ sites, which uses neither symmetry nor diagonalization.
(iv)~The effective theory is checked against plain quadrature of Eq.~\eqref{eq:Sig}, for analyticity below the real axis, and against the exact result for a very deep bath.

\emph{Spin chain} (\code{tests/test_chain.py}).
(i)~For $L=8$, $C(s)$ agrees within $10^{-12}$ with a full diagonalization without symmetries.
(ii)~For $L=16$, the second, fourth, and sixth moments of its spectrum agree with the norms of nested commutators of sparse matrices.
(iii)~For $L=8$, the evolution of the density matrix in the real field of Eq.~\meq{field} reproduces Eqs.~\meq{response} and \meq{realpart}, including sign, prefactor, and phase.
(iv)~For $L=8$, the response at finite temperature, Eq.~\meq{response}, approaches $(\beta/4)$ times Eq.~\meq{GC} as $\beta\to0$; the relative difference is $9\times10^{-2}$, $9\times10^{-3}$, and $9\times10^{-4}$ at $\beta=0.1$, $0.01$, and $0.001$.
(v)~For $L=16$ and $\lambda=0.6$, the integral of Eq.~\meq{Cs} agrees within $10^{-9}$ with the sum over all pairs of levels, Eq.~\meq{GC}.
Both files also check the extraction on a known sum of exponentials.